\documentclass[conference]{IEEEtran}
\usepackage{fancyhdr} 
\IEEEoverridecommandlockouts

\usepackage{cite}
\usepackage{amsmath,amssymb,amsfonts}
\usepackage{algorithmic}
\usepackage{graphicx}
\usepackage{textcomp}
\usepackage{xcolor}
\usepackage{url}
\usepackage{listings}
\usepackage{bm}
\usepackage{comment}
\usepackage{multirow}
\usepackage{tablefootnote}
\usepackage{hyperref} 
\usepackage[table]{xcolor}
\usepackage{booktabs}
\usepackage{tabularx}

\usepackage{siunitx}
\usepackage{diagbox}
\usepackage{caption}

\def\BibTeX{{\rm B\kern-.05em{\sc i\kern-.025em b}\kern-.08em
    T\kern-.1667em\lower.7ex\hbox{E}\kern-.142emX}}

\begin{document}

\title{Architecture-Agnostic Exascale Star-by-Star Simulation of Our Galaxy}

\IEEEaftertitletext{\vspace{-2.5\baselineskip}}

\author{\IEEEauthorblockN{Keiya Hirashima}
\IEEEauthorblockA{\textit{RIKEN}\\
Wako, Japan \\
{\small keiya.hirashima@riken.jp}}
\and
\IEEEauthorblockN{Naoto Harada}
\IEEEauthorblockA{\textit{The University of Tokyo}\\
Tokyo, Japan\\
{\small hrdnot-3997@g.ecc.u-tokyo.ac.jp}}
\and
\IEEEauthorblockN{Takayuki R. Saitoh}
\IEEEauthorblockA{\textit{Kobe University} \\
Kobe, Japan\\
{\small saitoh@people.kobe-u.ac.jp}}
\and
\IEEEauthorblockN{Kentaro Nomura}
\IEEEauthorblockA{\textit{Preferred Networks, Inc.}\\
Tokyo, Japan \\
{\small subarutaro@preferred.jp}}
\and
\IEEEauthorblockN{Masaki Iwasawa}
\IEEEauthorblockA{
\textit{Matsue College}\\
Matsue, Japan \\
{\small masaki@matsue-ct.ac.jp}}
\and
\IEEEauthorblockN{Dennis Bollweg}
\IEEEauthorblockA{
\textit{Flatiron Institute}\\
New York, USA \\
{\small dbollweg@flatironinstitute.org}}
\and
\IEEEauthorblockN{Kohji Yoshikawa}
\IEEEauthorblockA{
\textit{University of Tsukuba}\\
Tsukuba, Japan \\
{\small kohji@ccs.tsukuba.ac.jp}}
\and
\IEEEauthorblockN{Yohei Miki}
\IEEEauthorblockA{
\textit{The University of Tokyo}\\
Kashiwa, Japan \\
{\small ymiki@cc.u-tokyo.ac.jp}}
\and
\IEEEauthorblockN{Tetsuro Asano}
\IEEEauthorblockA{
\textit{Universitat de Barcelona}\\
Barcelona, Spain \\
{\small asano@fqa.ub.edu}}
\and
\IEEEauthorblockN{Yutaka Hirai}
\IEEEauthorblockA{
\textit{Koeki University} \\
Sakata, Japan \\
{\small yutaka.hirai@koeki-u.ac.jp}}
\and
\IEEEauthorblockN{Takashi Okamoto}
\IEEEauthorblockA{
\textit{Hokkaido University}\\
Sapporo, Japan \\
{\small takashi.okamoto@sci.hokudai.ac.jp}}
\and
\IEEEauthorblockN{Kana Moriwaki}
\IEEEauthorblockA{
\textit{The University of Tokyo}\\
Tokyo, Japan \\
{\small kana.moriwaki@phys.s.u-tokyo.ac.jp}}
\and
\IEEEauthorblockN{Junichiro Makino}
\IEEEauthorblockA{
\textit{Kobe University}\\
Kobe, Japan \\
{\small jmakino@people.kobe-u.ac.jp}}
\and
\IEEEauthorblockN{Matthew T. Bettencourt}
\IEEEauthorblockA{
\textit{NVIDIA}\\
Bologna, Italy \\
{\small Mattb@nvidia.com}}
\and
\IEEEauthorblockN{Laura Morgenstern}
\IEEEauthorblockA{
\textit{NVIDIA}\\
Wuerselen, Germany \\
{\small lmorgenstern@nvidia.com}}
\and
\IEEEauthorblockN{Mathis Bode}
\IEEEauthorblockA{
\textit{J\"{u}lich Supercomputing Centre}\\
J\"{u}lich, Germany \\ 
{\small m.bode@fz-juelich.de}}
\and
\IEEEauthorblockN{Michiko S. Fujii}
\IEEEauthorblockA{\textit{The University of Tokyo}\\
Tokyo, Japan \\
{\small fujii@astron.s.u-tokyo.ac.jp}}
}

\maketitle

\thispagestyle{fancy}
\lhead{}
\rhead{}
\chead{}
\lfoot{\footnotesize{SC26, November 15-20, 2026, Chicago, Illinois, USA\newline 979-8-3195-4789-7/26/\$31.00 \copyright 2026 IEEE}}
\rfoot{}
\cfoot{}
\renewcommand{\headrulewidth}{0pt}
\renewcommand{\footrulewidth}{0pt}

\begin{abstract} 
Resolving individual stars in simulations of the Milky Way (MW), where we live, is essential to understanding its formation and time evolution. Recent multi-wavelength, multi-modal observations have shown the detailed structures of the MW. {Correspondingly}, high-resolution simulations that resolve individual stars with multiphysics are required. Leveraging exascale systems, we present PHEASANT: star-by-star MW Galaxy simulations including physics across multiple spatiotemporal scales with up to {5.4} trillion particles, $\sim$10,000 times more particles than the state-of-the-art. On Aurora, our code processes {144} billion particles per second using {60,236} GPUs, approximately three times the throughput of a state-of-the-art $N$-body/smoothed particle hydrodynamics simulation, while its gravitational interaction kernel achieved {976}~PFLOP/s in FP32. The code is highly portable, achieving {101 billion and 135 billion} particles processed per second with {37,908 GPUs on OLCF Frontier and 20,736 GPUs on JSC JUPITER}, respectively, while maintaining high kernel performance across Intel, AMD, and NVIDIA GPUs.

\end{abstract}


\section{Justification for ACM Gordon Bell Prize}
Our highest-resolution Milky Way simulation used {5.4} trillion particles, 
$\sim10,000\times$ those in the state-of-the-art simulations. It processed {144} billion particles/second (BP/s) with {976} PFLOP/s for gravity kernel on {10,040} Aurora nodes ({60,236} GPUs), {101 BP/s on 9,477 Frontier nodes (37,908 GPUs)}, and 135 BP/s on {5,184} JUPITER nodes {(20,736 GPUs}).

\vspace{0.0cm}
\section{Performance Attributes}

\begin{table}[t]
    \vspace{-0.2cm}
    \centering
     \rowcolors{3}{gray!10}{white}
    \begin{tabularx}{0.9\columnwidth}{p{0.45\columnwidth}X}
        \toprule
        \rowcolor{white}
        Performance attributes & Our submission \\
        \midrule
       Category of achievement  &  scalability, time-to-solution, peak performance \\
       Type of method used  &   explicit\\
       Results reported on the basis of  &   whole application including I/O, kernel only \\
       Precision reported  &   single, double\\
       System scale    &  full-scale system \\
       Measurement mechanism & timers, FLOP count  \\ \bottomrule
    \end{tabularx}
    \label{tab:performance_attributes}
    \vspace{-0.5cm}
\end{table}
\newpage

\section{Overview of the Problem}\label{sec:problem}

\begin{figure}[htbp]
  \centering
  \includegraphics[width=\linewidth]{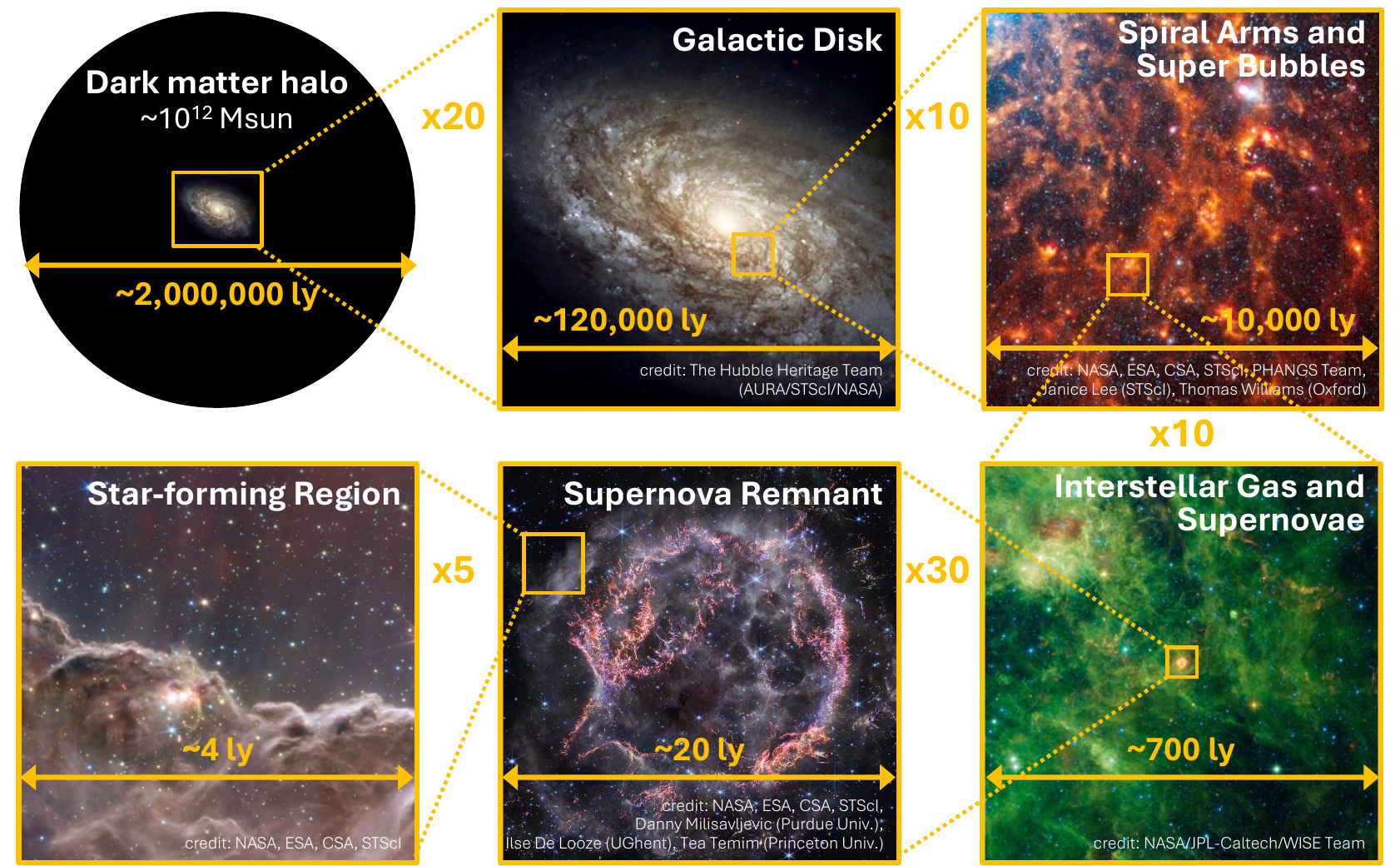}
  \vspace{-0.5cm}
  \caption{Structures of disk galaxies on multiple scales. {\it Top left and middle}: NGC 4414, a disk galaxy similar to the Milky Way Galaxy, taken with the Hubble Space Telescope, {\it top right}: NGC628, a disk galaxy with spiral arms and bubble structures taken with the JWST, {\it bottom left}: Carina star forming region taken with the JWST,  {\it bottom middle}: Cassiopeia A supernova remnant taken with the JWST, {\it bottom right}: turbulent interstellar gas around Cassiopeia A taken with Wide-field Infrared Survey Explorer.
  }
  \label{fig:disk_galaxy}
  \vspace{-0.5cm}
\end{figure}

The Milky Way (MW) Galaxy is the galaxy we live in.  As illustrated in Fig.~\ref{fig:disk_galaxy}, the MW is a disk galaxy with a diameter of 100,000--200,000 light-years (ly) and contains a few hundred billion stars. It is enclosed by a dark matter halo that is about 100 times more massive than the disk's total mass. 
We can observe the MW at the scale of individual stars, a level of detail inaccessible in external galaxies.
However, we only see it edge-on from inside the disk, and given that the age of the Universe is 13.8 billion years, we can observe only a {\it snapshot} of its evolution.
From numerical simulations of MW-like galaxy models, we know that the structures of the MW, such as spiral arms (see Fig.~\ref{fig:disk_galaxy}), are not static but dynamically moving on a timescale of 100 million years (Myr). Such spiral dynamics and small-scale phenomena, e.g., star formation and supernova (SN) explosions, are coupled. It is also known that the dynamical evolution of the disk structure is closely coupled with the dark matter halo.

In recent years, observations from various types of cutting-edge telescopes, such as the Atacama Large Millimeter/submillimeter Array (ALMA), Gaia, and the James Webb Space Telescope (JWST), have yielded exceptionally detailed information about the MW. 
For example, ALMA provides a view of the MW at radio wavelengths, revealing the distributions of cold interstellar gas and dust. On the other hand, X-rays and gamma rays detect high-temperature gas.
Optical and near-infrared observations with JWST have shown the distribution of stars and spectroscopic data.
In addition, six-dimensional data (positions and velocities) of individual stars observed with Gaia have revealed rich dynamical structures of the MW\cite{2018Natur.561..360A}. These various observational data serve as key clues for understanding the MW's history.

Time evolution of galaxies, including the MW, is a multi-scale and multi-physics problem; the entire galaxy extends to 2,000,000\,ly, whereas star-forming regions and SN shells are on the 10\,ly scale (see Fig.~\ref{fig:disk_galaxy}). The timescale also spans a wide range; the rotation time of the MW disk is 200 million years (Myr), while the SN shell expands on a 100-yr timescale. In terms of the underlying physics, gravity acts as a long-range force over all distances. The spiral arm structures in the disk dynamically interact with the dark matter halo, and within the arms, cold gas gravitationally collapses to form new stars. 
In contrast, hydrodynamics, governed by short-range forces, regulates star formation on small scales and the thermal evolution of supernovae (SNe)\cite{2022Natur.601..334Z}.

SNe contribute to the enrichment of elements in galaxies. Elements are synthesized inside stars and released into the surrounding interstellar gas through SN explosions. 
Part of the gas is blown upward from the disk and into the halo, a process known as a galactic fountain. Some fraction of it is thought to cool over time and eventually accrete back onto the disk\cite{2023Natur.623..292K}, where cold gas in the spiral arms forms new generations of stars. As a result of this cycle, the elements in the MW have been enriched, and planets like the Earth are formed from such materials. 

To understand the full picture of the MW Galaxy, numerical simulations that incorporate all physical processes across all scales are crucial, as they are tightly coupled to one another. However, the increase in computational cost required to capture the multi-scale and multi-physics nature of the MW Galaxy introduces nontrivial complexities. As the simulation resolution increases, the required timestep becomes progressively smaller in certain regions, such as those around SN explosions. Although these regions occupy only a small fraction of the total volume, they are often distributed across multiple computational nodes, necessitating frequent inter-node communication even for short-range forces. These multi-scale, multi-physics characteristics degrade scalability in massively parallel computations and hinder efficient GPU utilization. Consequently, massively parallelized single-galaxy-scale simulations have not yet been demonstrated on exascale supercomputers.

We present the PHEASANT simulations\footnote{\url{https://pheasant-galaxy.org/}}: the first $N$-body/smoothed-particle hydrodynamics (SPH) simulation of an MW-sized galaxy on heterogeneous exascale systems, achieving star-by-star resolution, which is 10,000 times higher resolution than the current state-of-the-art \cite{Richingsetal2022}. 
With trillions of particles, we resolve individual stars and model their SN feedback self-consistently within a galactic-scale simulation. Such a simulation reveals how individual stars, such as the Sun, contribute to the overall structure of the MW through multiple physical processes.

Our code is fully portable across Intel, AMD, and NVIDIA GPU architectures using both SYCL and CUDA, as well as multiple CPU architectures, and is optimized to the algorithmic peak. In addition, some optimized kernels are automatically generated and have achieved high efficiency across multiple architectures. Some small timesteps are skipped by using an AI surrogate model. This also improves time-to-solution for practical simulations.

\section{Current State of the Art}

$N$-body/SPH simulations are widely used for galaxy simulations. Stars and dark matter (DM) are modeled as $N$-body particles contributing as gravitational sources. In contrast, interstellar gas is modeled with SPH particles, and the gas distribution is realized with the distributions smoothed by the kernel radius, which is typically the size of 100 SPH (gas) particles.
The total number of particles for the gravity calculation includes DM, star, and gas particles, whereas the hydrodynamical calculations include only gas particles.

The gravitational (long-range) force is given by
\begin{equation}
  \bm F_{{\rm grav},i} = - G \sum_j \dfrac{m_i m_j}
      {(r_{ij}^2+\epsilon_i^2 +\epsilon_j^2)^{3/2} } \bm r_{ij},
  \label{eq:interation}     
\end{equation}
where $\bm r_i$, $m_i$, and $\epsilon_i$ are the position,
mass, and softening parameter of particle $i$, and $G$ is the gravitational
constant, respectively, and $\bm r_{ij} = \bm r_i - \bm r_j$ and $r_{ij} = \| \bm r_{ij} \|$. Since gravity is a long-range force, the summation includes all particles. 
The computational cost is $\mathcal{O}(N^2)$, {where $N$ is the number of particles}, but some efficient methods, such as the Barnes-Hut octree scheme ($\mathcal{O}(N \log N)$)\cite{BarnesHut1986}, are usually used.

For the hydrodynamical (short-range) interactions of the density-independent formulation of SPH\cite{SaitohMakino2013}, the physical quantities are given by
\begin{align}
q_i &= \sum_{j} U_j W(r_{ij},h_i)\\
\bm F_{\mathrm {hydro},ij} &= -(\gamma -1) \sum_{j} U_i U_j  \nonumber \\
 & \quad\;\times \left( 
 \frac{f_{ij}}{q_{i}} \nabla_i W(r_{ij}, h_i)  + \frac{f_{ij}}{q_{i}} \nabla_i W(r_{ij}, h_j) \right ), \\
 \label{eq:interaction_hydro}
\frac{dU_i}{dt} &= (\gamma-1) \sum_{j}\frac{U_i U_j}{q_i} f_{ij} \bm v_{ij} \cdot \nabla_i W(r_{ij},h_i),
\end{align}
where $U_i$, $q_i$ and $h_i$ represent the internal energy, energy density, and a kernel radius of particle $i$, respectively. Here, $f_{ij}$ is a physical quantity, and $v_{ij}$ is the relative velocity between particles $i$ and $j$. 
The parameter $\gamma$ is a specific heat ratio, and $W$ is a compact support kernel function. Unlike gravity, hydrodynamic interactions are short-range, and only neighboring particles within the kernel size are used to evaluate the physical quantities. Hence, summations are limited to the local particles, typically over the $\sim100$ nearest neighbor particles.

Since galaxies are multiscale physical problems, hierarchical and individual-timestep schemes \cite{HernquistKatz1989}, in which each particle has its own timestep (sub-step), have been widely used. These schemes suited CPU architectures and relatively small parallel simulations. However, they introduce communication overhead that limits scaling beyond a few thousand CPU cores \cite{Springel+21,Hopkins+2018}. With hierarchical timesteps, only a small fraction of particles are advanced in each sub-step, but tree construction and related MPI communication costs remain comparable. This problem becomes worse on GPUs.

\begin{figure} 
  \centering 
  \includegraphics[width=7.0cm,clip]{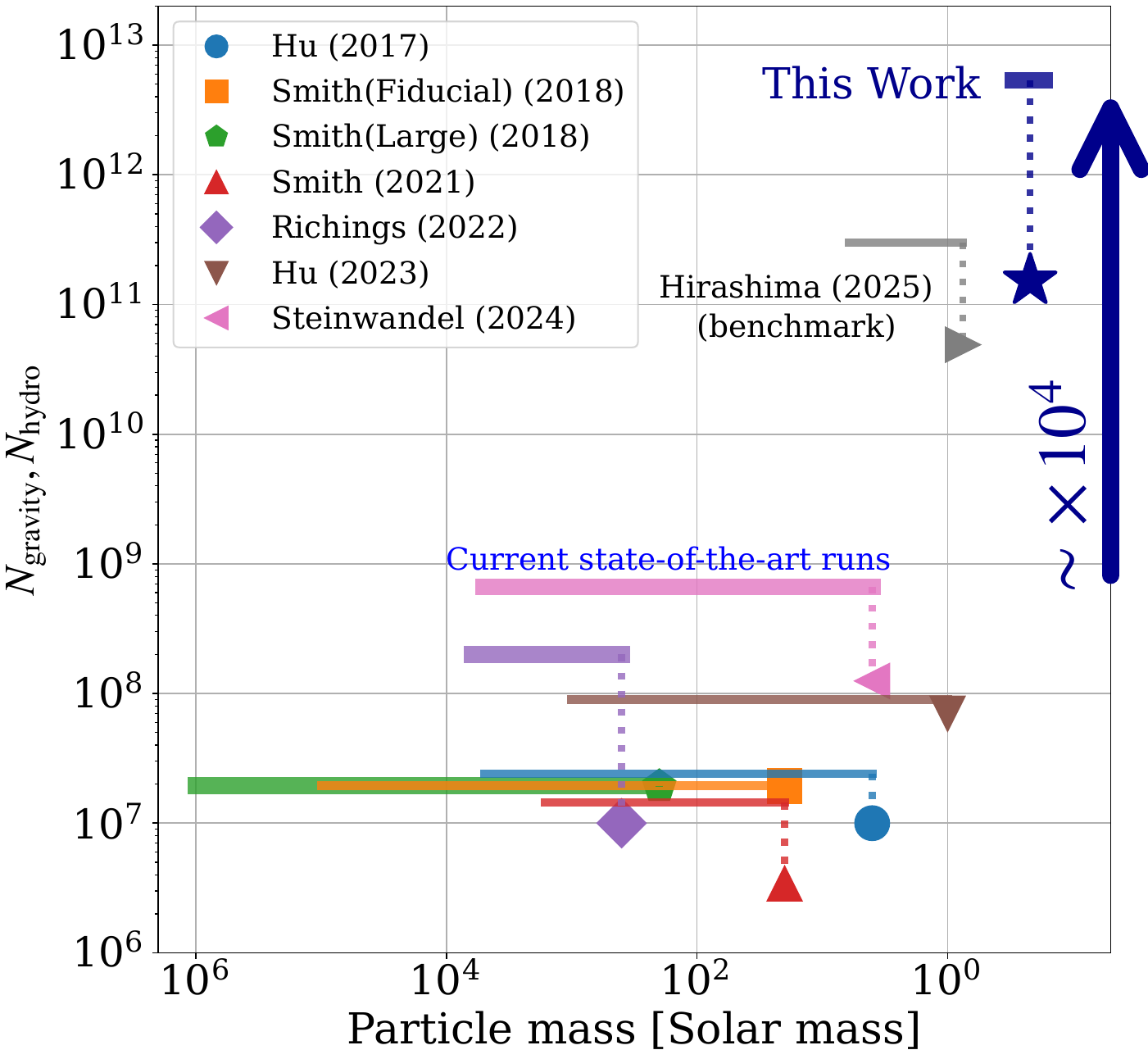}
  \vspace{-0.2cm}
  \caption{Mass resolution and numbers of gravity ($N$-body and SPH) and hydro (gas; SPH) particles in state-of-the-art simulations of isolated disk galaxies.
  References are \cite{Hu+2017, Smith+18, Smith+21, Richingsetal2022, Steinwandel+24a,Hirashima_SC25}.
 The symbols show the number of hydro (gas) particles ($N_{\mathrm { hydro}}$) as a function of their mass resolutions. The horizontal bars represent the number of gravity particles ($N_{\mathrm{gravity}} = N_{\mathrm{DM}} + N_{\mathrm{hydro}}+N_{\mathrm{star}}$). The left and right edges of each bar indicate the mass resolutions of DM and hydro (gas) particles, respectively. Colors match the symbols, and dotted lines connect the same simulations. We note that Hirashima (2025)\cite{Hirashima_SC25} is a benchmark run, but the others are production runs. We also note that only Richings (2022)\cite{Richingsetal2022} is for an MW-size galaxy simulation, but the others are for 10--100 times smaller galaxies. 
 } 
  \label{fig:Res} 
  \vspace{-0.5cm}
\end{figure}

Therefore, current state-of-the-art simulations are typically limited to an order of $10^8$ particles for both hydro and gravity (see Fig.~\ref{fig:Res}).
To model the MW Galaxy with a total mass of an order of $10^{12}$ $M_{\odot}$ \cite{McMillan2017}, the single particle mass (mass resolution) of the previous simulations is one thousand times coarser than the solar mass (the mass of typical stars in the MW), whereas a mass resolution of gas in those of a smaller galaxy by 10 to 100 times than the MW reached $1$--$4~M_{\odot}$ \cite{Hu+23,Steinwandel+24a} (see Fig.~\ref{fig:Res}). In addition, they adopted lower mass resolution (higher particle mass) for DM particles. For example, the highest mass resolution of stars and gas of an MW-size galaxy reached $400 ~M_{\odot}$, but the DM was limited to $\sim 10^4~M_{\odot}$ \cite{Richingsetal2022}.
Such a large gap in mass resolution between the DM halo and the disk of gas and stars poses a risk of numerically induced heating of the disk.

Thus, there are two points we need to address to achieve higher resolution: a pure increase in the force calculation among particles and an increase in the number of small sub-steps. The simple increase in the cost of force calculations can be mitigated using GPUs.

\begin{figure*}[htbp]
  \centering
  \includegraphics[width=0.75\linewidth]{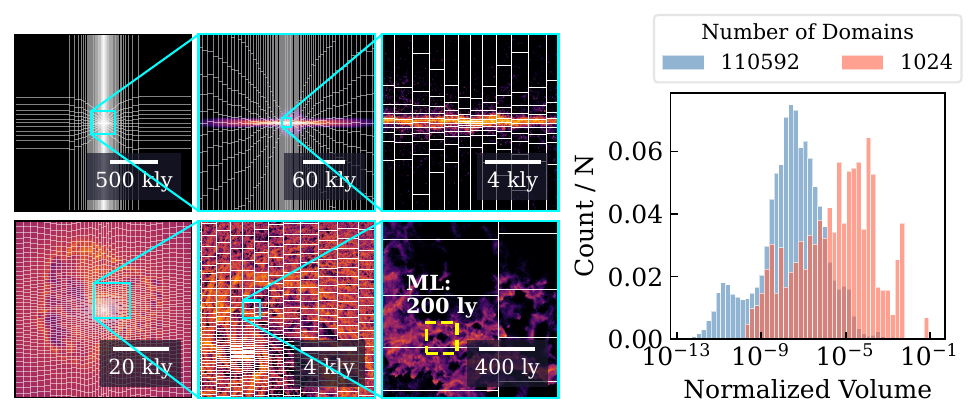}
  \vspace{-0.3cm}
  \caption{Examples of domain coordinates (left) and probability distribution of domain volumes (right). The left panels present examples of decomposed domains from large to small scales from left to right. The top- and bottom-row panels show the edge-on and face-on views of the galactic disk, respectively.}
  \label{fig:domain}
    \vspace{-0.3cm}
\end{figure*}

CRK-HACC \cite{2025hpcn.conf...25F}, one of the Gordon-Bell Prize finalists in 2025, is also a current state-of-the-art $N$-body/SPH simulation, although its targeting model is not a MW-like galaxy but cosmological large-scale structure formation simulations that also include multi-physics processes. 
The number of particles processed per second is a good indicator to evaluate the performance of particle-based codes.
CRK-HACC achieved 46.6 billion particles processed per second using 9k nodes and 36k AMD MI250X GPUs on the OLCF Frontier by porting the entire algorithms, including time integration, tree construction, and force calculation, to GPUs. Their total number of particles was four trillion. 

For the timestep problem, CRK-HACC also simplified the implementation of those physical models and ignored cross-domain effects to reduce inter-node communication.
Even though they adopted hierarchical timesteps, the sub-steps only had to evaluate short-range hydrodynamical forces within each node. Consequently, the number of their global timesteps, which require global communication, was only $\sim600$.
However, such simplifications cannot be applied to an MW-like galaxy simulation due to its inhomogeneous mass distribution. 

Fig.~\ref{fig:domain} shows an example of our domain distributions. The domain volume of the outermost region is eight orders of magnitude larger than the smallest ones in the central region. The smallest domain reaches $10^{-12}$ of the entire volume for $\sim 10^5$ parallel computing. Because the domain size is comparable to that of SN bubbles, meaning the effect often spreads across multiple domains, MPI communication is inevitable even for short-range force calculations at every step.
In contrast, the domain size in cosmological simulations is larger than that of SN bubbles, and calculating short-range forces does not require inter-node communication in a single sub-step, and the mass distribution is more homogeneous, naturally achieving better load balance than MW-like galaxy simulations.

If the problem is not multi-physics but is either purely $N$-body or SPH, load balancing is easier. 
Bonsai, a pure $N$-body simulation code, achieved 50 billion particles processed per second using Titan supercomputer 18.6k NVIDIA K20 GPUs (a Gordon-Bell Prize finalist in 2014) \cite{Bedorfetal2014}. They adopted a model similar to ours for the MW Galaxy.
Shamrock \cite{2025MNRAS.539....1D} is a parallelized GPU-enabled SPH code developed for astrophysical problems. They achieved 8.73 billion particles processed per second using 1k NVIDIA A100 GPUs for a Sedov-Taylor blast problem\footnote{Although the details have not been reported, on their website \url{https://shamrock-code.github.io/}, they claimed to have achieved 220 billion particles processed per second using 12k Intel Max 1550 GPUs on the ALCF Aurora.}.

Hereafter, we present how we achieve GPU acceleration in a portable way across multiple platforms and reduce the number of sub-steps using an AI surrogate model.

\section{Innovations Realized}

\subsection{Overview}

\begin{figure}[htbp]
  \centering
  \includegraphics[width=0.9\linewidth]{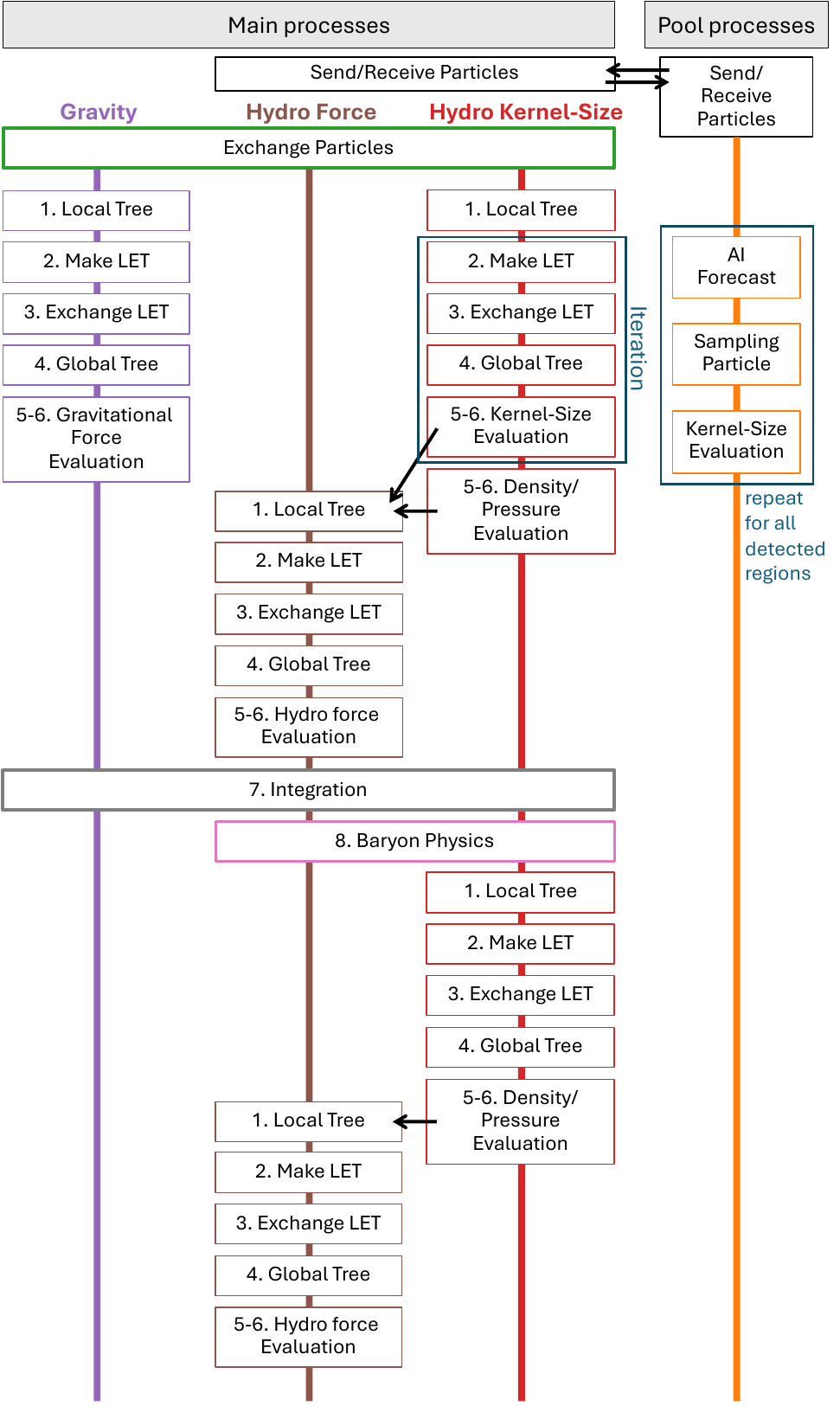}
  \vspace{-0.2cm}
  \caption{Overview of the calculation. The left three lines indicate the three main calculation flows using a tree structure. The rightmost line indicates the flow using deep learning. Black arrows indicate the data transfer between the flows. The numbers indicate those used in the main text.}
  \label{fig:overview}
  \vspace{-0.5cm}
\end{figure}

We have developed ASURA-FDPS-ML \cite{Hirashima2025ApJ,Hirashima_SC25} to accelerate $N$-body/SPH simulations on systems with GPUs.
An overview of our code is shown in Fig.~\ref{fig:overview}. All MPI processes are divided into two groups: Main and Pool processes. The former processes calculate the gravitational and hydrodynamical interaction forces and integrate the particles using equations~(\ref{eq:interation}) and (\ref{eq:interaction_hydro}). The latter processes are reserved for handling a surrogate model for SN explosions, including a deep-learning model \cite{Hirashima2025ApJ}. We adopt a shared timestep, replacing the sub-steps necessary for hydrodynamics with the AI surrogate model. The number of pool processes is typically less than 50 (see Sec.\ref{sec:ML} for more detail).

We adopt density-independent SPH (DISPH) for hydrodynamics, which can properly handle contact discontinuities. For gravity, we adopt the Barnes-Hut octree scheme, because open boundary conditions, like a single galaxy, do not benefit from an FFT-based solver for the Poisson equation using the particle-mesh (PM) scheme.

At the beginning of each step, the particles are exchanged among MPI processes. The main calculation proceeds as follows: 1. making a local tree structure, 2. making a local essential tree (LET), a subtracted tree-structure for distant domains \cite{Warren_Salmon_92}, for the other domains, 3. exchanging LETs, 4. making a global tree using the LETs, 5. walking the global tree and making particle lists for interaction calculations (interaction list), 6. interaction evaluation, 7. integration, 8. star formation, feedback, etc., 9. hydrodynamical calculation after changing hydro particles.

The framework of the integration above has been developed as a public library, Framework for Developing Particle Simulators (FDPS)\footnote{https://jmlab.jp/fdps/} \cite{Iwasawaetal2016}, a general-purpose, high-performance library for particle simulations. For this study, FDPS has been enhanced for high-performance computing and GPU usage with CUDA. The improvement tested here will be included in future releases of FDPS.

The gravitational force is a long-range force, whereas hydrodynamical interactions are short-range. Therefore, the tree structures are separately built. For the hydro force and kernel size calculations, we separated the tree because the MPI communication patterns differ. For the density and pressure calculations, we can reuse the tree for kernel-size computation. For hydrodynamics, the kernel size must first be determined. Density and pressure calculations can be performed after the kernel size is computed. 
The hydrodynamic force calculation must be performed after both kernel-size and density/pressure computations. The gravity and hydrodynamic force calculations are independent. After evaluating all the forces, particle integration is performed. After the integration, subgrid physics such as star formation, cooling/heating, and feedback are applied. These subgrid physics change the mass and energy of gas particles; we have to re-evaluate their density, pressure, and force by rebuilding the trees. 

The bottleneck in the single-step is the evaluation of the gravitational force. This part is accelerated using GPUs as described in the following sections. On the other hand, the hydrodynamical force evaluations are inefficient using GPUs owing to their short interaction lists (the typical number of interacting particles per particle is $\sim 100$).

Another bottleneck is the number of required sub-steps. The step size decreases with $\propto \rho/m^{1/3} \propto m^{5/6}$, where $\rho$ is the gas density and $m$ is the gas particle mass. In particular, the timestep required for the expanding SN shell is only $\sim 30$ years in our highest-resolution run. We therefore adopted an AI surrogate model and skipped the smallest timesteps. Hereafter, we describe the key innovations. 

\subsection{GPU acceleration}
\label{sec:GPU_acceleration}
The bottleneck of the calculation is the gravitational force calculation. We therefore developed the gravitational force calculation kernel using both CUDA and SYCL. With SYCL, the code is compatible with multiple platforms. We describe portability in more detail in Section \ref{sec:multiple_plafroms}.

\begin{figure*}[htbp]
  \centering
  \includegraphics[width=1.\linewidth]{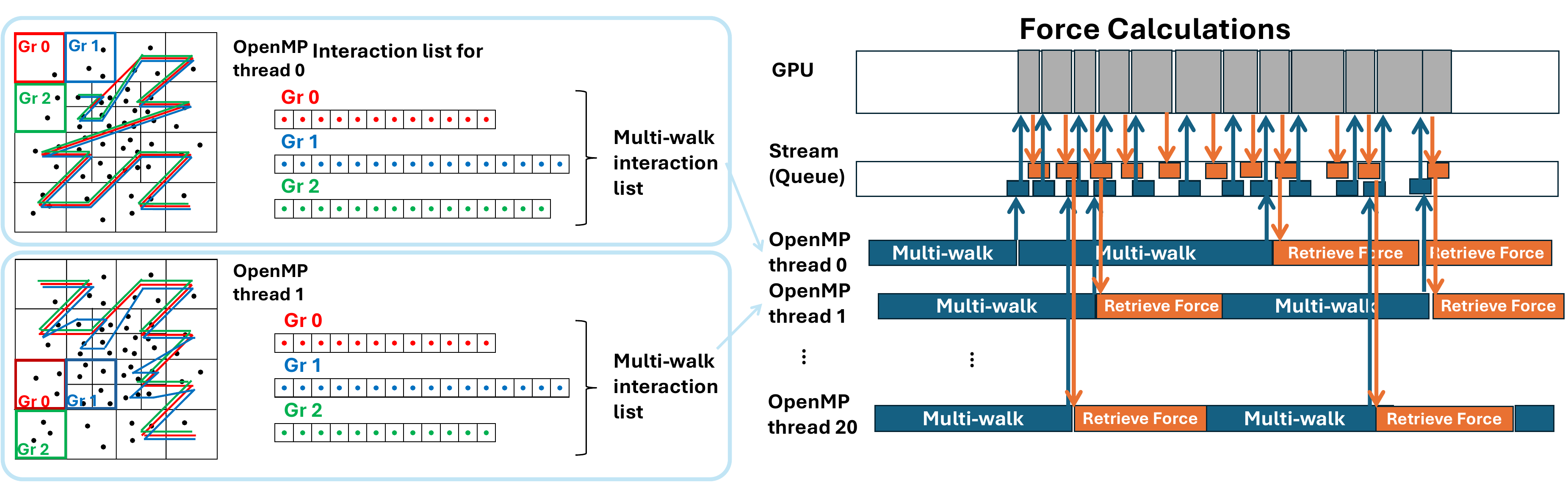}
  \vspace{-0.4cm}
  \caption{Schematic picture of the gravitational force calculation using GPUs. Up to 20 streams (queues) are prepared for each GPU (tile/GCD). Each OpenMP thread walks the tree and generates a list of particles to be sent to the stream. Once a large enough number of lists are ready, the thread sends them to the stream. Then it checks the stream to see whether a set of lists completes the force calculation. If so, the thread retrieves the force and goes to the next tree traversal. If not, it directly goes to the next tree traversal.}
  \label{fig:stream}
  \vspace{-0.4cm}
\end{figure*}

We also optimized the host-device data transfer. 
In gravitational interaction calculations using tree structures, interaction lists are generated for a particle group via tree traversal (tree-walk). 
In an implementation that launches a separate kernel for each particle group in sequence, the interaction lists are too short to fully utilize GPUs, exposing host-device data transfer overhead and providing insufficient parallelism.
We therefore adopted the multiple-walk scheme \cite{Hamada2009GB}, which batches multiple particle groups, along with their corresponding interaction lists, and sends them to the GPU at once (see Fig.~\ref{fig:stream}).

However, a simple multiple-walk still cannot continuously supply enough work to fully utilize the GPUs.
We therefore use multiple CUDA Streams (or SYCL queues) to process multiple particle groups concurrently.
Using OpenMP threads, each thread walks the tree and makes multiple interaction lists. Once the total number of lists reaches a sufficiently large count, the thread sends them to the Stream (queue).
Hereafter, we call the implementation `non-blocking', while we call the former `blocking'. We use 8 queues on Aurora, 7 queues on Frontier, and  20 Streams on JUPITER. On Aurora and Frontier, the number of queues matches the number of available OpenMP threads, while on JUPITER, 20 Streams provide the highest throughput.
Each thread checks whether a set in the list has completed all gravitational force calculations on the GPU. If so, the thread retrieves the force. If not, it walks the tree and generates interaction lists for new particle groups. {\bf With this scheme, the efficiency of the gravity kernel calculation increased from 42\% to 62\% on an NVIDIA GH200 ($\times1.5$ speedup)}.

In this scheme, all particle data, such as position, velocity, and mass, are stored in double precision. When particle data are sent to GPUs, they are cast to single precision.

For NVIDIA GPUs, we leverage Unified Memory on NVLink-C2C-connected CPU-GPU systems to offload sorting and merging operations on FDPS reallocatable arrays to GPUs using NVIDIA CUDA kernels and CUB primitives. FDPS reallocatable arrays are pooled-memory containers that reduce the cost of repeated allocations by reserving sufficiently large memory pools and reusing them across allocation and resizing operations. In ASURA-FDPS-ML, the major computation elements, including dark matter-, star-, and gas-particle data, are stored in these reallocatable arrays. We integrated this backend into the tree-construction path without explicitly allocating separate GPU-side copies of particle and tree arrays. Because the data remain in Unified Memory, the original FDPS data structures can be accessed directly by both the CPU-side framework and GPU kernels. In tree construction, we offload sorting, merging, and gathering lists and indices to GPUs.
We further avoid redundant work by sorting only the newly appended elements and merging them into the already-sorted local portion. The optimized path is activated only when Unified Memory is enabled, and the problem size is sufficiently large ($\sim 10^5$ elements per list), while the original implementation remains available as a fallback. This implements a high-impact yet low-intrusion GPU-acceleration path that preserves the existing FDPS data model while shifting the dominant ordering and data-reorganization steps to the GPU via CUB primitives and custom CUDA kernels.

For AMD MI250X GPUs on Frontier, we leveraged the high-bandwidth memory (HBM) to accelerate the dominant Morton sorting and particle-reordering stages of FDPS tree construction using HIP, hipCUB, and rocPRIM. Local trees were processed using hipCUB radix sort, while global trees sorted only newly received LET particles and merged them with the already sorted local prefix using rocPRIM.
We further reduced redundant transfers by exploiting the fact that every force-receiving particle is a member of the interaction list: we transferred only the interaction list to the GPU, where we generated both the sorted interaction list and the sorted array of the force-receiving particles.

\subsection{Multiple platforms}
\label{sec:multiple_plafroms}

Architecture agnosticism is a mandatory requirement for establishing community-wide-deployed software. 
Users may use the software on a system that the original developers cannot access. 
Thus, supporting multiple platforms is also an essential step toward fully utilizing the diverse range of recent HPC platforms (architectures, interconnects, hardware vendors, compilers, etc.). 

In the case of $N$-body/SPH simulations, the bottleneck is always the computation of interaction kernels. We automated the optimizations of interaction kernels by developing {Particle-particle Interaction Kernel Generator} (PIKG{\footnote {\url{https://github.com/FDPS/PIKG}}}), which generates optimized codes for many different architectures from the descriptions of interaction kernels written in a simple domain-specific language (DSL). For this study, we generated interaction-kernel descriptions for gravity, hydro force, hydro density, and pressure calculations on AVX2, AVX-512, Arm SVE, and CUDA. For CUDA, we also wrote a more optimized version. 
SYCL is also a scope of developing PIKG. 
SYCL works not only on Intel GPUs but also on NVIDIA and AMD GPUs. Currently, the SYCL version of the gravitational force kernel is hand-written and compiled with Intel oneAPI DPC++/C++ Compiler for Intel GPUs and AdaptiveCPP \cite{AdaptiveCPP} for NVIDIA and AMD GPUs. 
However, PIKG will support SYCL in the near future. 
We keep tree construction and traversal on CPUs because this part is still hard to generate automatically.

\subsection{MPI communication}
The speed of MPI communication is crucial for massively parallelized simulations. As shown in Fig.~\ref{fig:domain}, a realistic galaxy model is multi-scale and highly inhomogeneous. For each integration timestep, both short-range (hydro) and long-range (gravity) interactions must be evaluated (see Fig.~\ref{fig:overview}), and their communication patterns and the number of communications differ. 

Exchanging particle or tree data requires significant MPI communication. All such large-scale particle exchanges are managed by FDPS. For long-range force calculations, it is necessary to exchange all LET data among all domains (all MPI processes, excluding pool processes). Since the standard \texttt{MPI\_Alltoall} involves significant overhead, FDPS adopts a global communication scheme consisting of three stages organized along the three spatial dimensions (3D Alltoall).

\begin{figure}[htbp]
  \centering
  \includegraphics[width=0.9\linewidth]{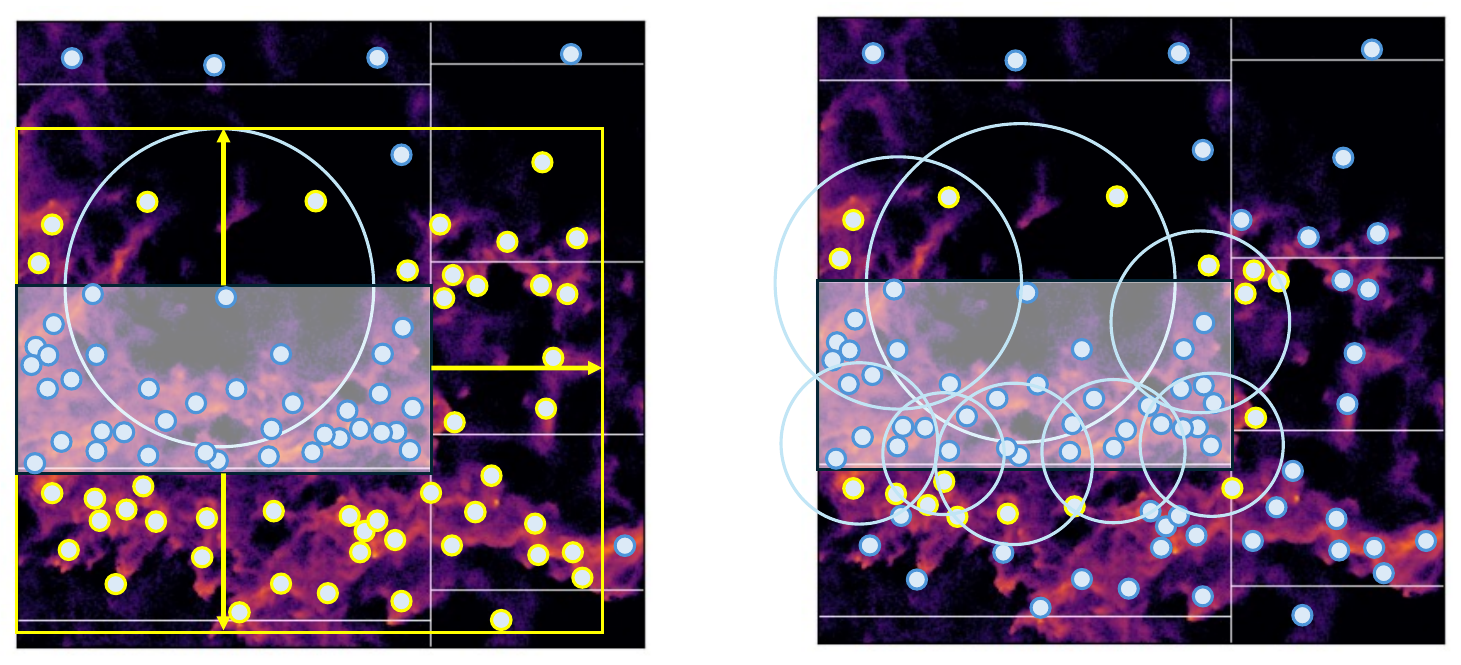}
  \vspace{-0.2cm}
  \caption{Schematic picture of neighbor-particle exchange for short-range interactions. The white-shaded region indicates the target-domain particles, which require all neighbors within the kernel radius, drawn as light-blue circles. The yellow particles are neighbor particles sent from neighbor domains. Left: neighbors are defined as all the particles inside the boundary region, which is the domain coordinate plus the largest kernel size. This requires particle exchange only once, but the number of neighbors is large. Right: neighbors are determined based on the particles inside the kernel size of each particle. This requires particle exchange twice, but the number of exchanged particles is much smaller. }
  \label{fig:neighbors}
\end{figure}

For short-range interactions, point-to-point (PtoP) communication is performed using \texttt{MPI\_Isend} and \texttt{MPI\_Irecv}. From the domain coordinates, MPI processes within the required distance are identified, and PtoP communication is performed only between them. 
In addition, the number of particles is minimized by searching for neighboring particles within the kernel size of each particle. As shown in Fig.~\ref{fig:neighbors}, this is crucial for our target model. The smallest domain size can be comparable to, or even smaller than, the required kernel size. 
One may think that each MPI process can have gas-particle data from its neighbors by setting the domain boundary regions. This scheme works well for a large-scale cosmological structure formation simulation because the particle distribution is relatively homogeneous. In the case of disk-galaxy simulation, however, the necessary boundary region sometimes reaches the neighbor's neighbor domain, and the number of boundary particles becomes a few times larger than the number of particles in the domain (see Fig.~\ref{fig:neighbors}). As a result, the total calculation time increases.

\subsection{AI surrogate model}
\label{sec:ML}
The smallest timestep is required to resolve the expanding SN shells, which are bubble structures shown in Fig.~\ref{fig:domain}.
Although the smallest timesteps are required only at the beginning of the expansion, a new SN explosion occurs approximately every 100 years in the MW, resulting in 25 SNe per global step (2500 years). As seen in Fig.~\ref{fig:domain}, the size of a shell of an SN in this rapid expansion phase is smaller than 100 light-years.

Once an SN explosion is detected, the ambient gas-particle data within a $200\times200\times200$\, light-year cube (see Fig.~\ref{fig:domain}) is sent to a pool process reserved for deep-learning prediction.
We used U-Net \cite{Ronneberger+15} with an extension in the dimensionality from 2D to 3D as a surrogate model \cite{Hirashima+23b,Hirashima2025ApJ}.
The model predicts the density, velocity, and temperature of the voxels 0.1 million years later, when the shock velocity has slowed to that of the surrounding gas. The voxel data are further converted to SPH particle data via sampling. The physical quantities necessary for the subsequent SPH calculation, such as the kernel size, are determined in the pool process. The sampled particles are then sent back to the main processes where the particles were originally located (see Fig.~\ref{fig:overview}). These calculations take much less time than the integration step using all main processes. 
Since the prediction time horizon (0.1 million years) is longer than the timestep (2,500 years in this simulation), the galaxy integration is performed without knowledge of the SN.

\begin{figure}[htbp]
  \centering
  \includegraphics[width=0.9\linewidth]{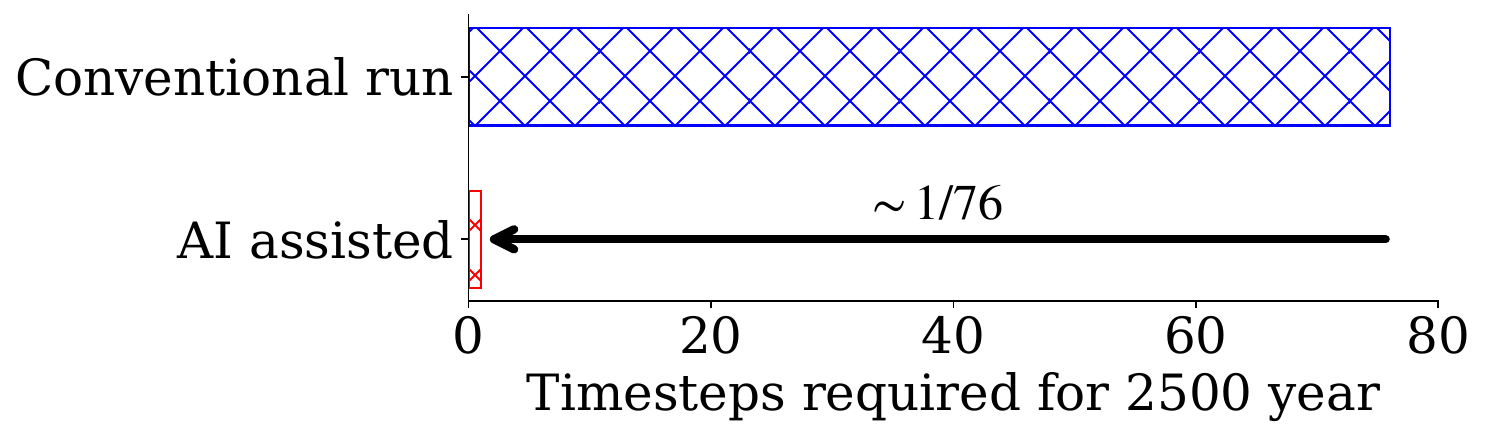}
  \vspace{-0.2cm}
  \caption{Comparison of the number of integration timesteps required to evolve the system over a 2500-year interval. The timestep for the conventional (non–AI-assisted) simulation is estimated following \cite{Hirashima_SC25}, adopting a Courant-Friedrichs-Lewy (CFL) factor of 0.3. The mass resolution is set to the finest run (0.4 solar mass). In contrast, in the AI-assisted configuration, our fiducial model can advance the system over the entire 2500-year evolution within a single integration step \cite{Hirashima_SC25}.}
  \label{fig:number_of_steps}
  \vspace{-0.5cm}
\end{figure}

We trained the AI surrogate model using TensorFlow \cite{tensorflow} on an NVIDIA A100 GPU for a day.
Real-time prediction during simulation was performed on CPUs because the model is too small to benefit from GPU acceleration.
The trained parameters can be converted to formats for multiple architectures, including x86, ARM, and NVIDIA GPUs, using ONNX \cite{onnxruntime}.
With this scheme, we can reduce the number of required steps to 1/76 (see Fig.~\ref{fig:number_of_steps}).

\section{How Performance Was Measured}

\subsection{System and Environment}

The Aurora consists of 10,624 nodes, each node has two Intel Xeon CPU Max 9470C processors (52 cores per CPU, 2.4 GHz) and six Intel Data Center GPU Max 1550 GPUs.
The CPUs and GPUs are connected via high-bandwidth PCIe and Xe Link fabric. 
Each GPU is composed of two tiles. 
The memory capacities are 64~GiB of HBM per CPU (128~GiB per node), 512~GiB of DRAM per CPU (1,024~GiB per node), and 128~GiB of HBM per GPU (768~GiB per node).
The theoretical peak performance of the single CPU and GPU is approximately 8.0~TFLOP/s and 21~TFLOP/s, respectively, in single-precision.

The Frontier consists of 9,856 nodes; each node has one 64-core AMD EPYC 7A53 CPU, of which 56 cores are used for computation and 8 cores are reserved for communication, and four AMD Instinct MI250X GPUs.
The CPUs and GPUs are connected via PCIe Gen4 and AMD Infinity Fabric.
Each MI250X GPU consists of two Graphics Compute Dies (GCDs) connected via Infinity Fabric.
The memory capacities are 512~GB of DDR4 memory per CPU (512~GB per node) and 64~GB of HBM2E per GPU (512~GB per node).
The theoretical peak performance of a single GPU GCD is approximately 23.9~TFLOP/s in single-precision and 47.8~TFLOP/s in packed single-precision, respectively.

The JUPITER Booster system consists of approximately 5,884 nodes, each with four NVIDIA GH200 Grace Hopper Superchips.
Each GH200 Superchip integrates an NVIDIA Grace CPU (72 cores, 3.1 GHz) and an NVIDIA H100 GPU, coupled via NVLink-C2C. In a node, all GPUs are connected via NVLink 4, and all CPUs are connected via CPU NVLink connections. Nodes are interconnected via InfiniBand, where each node has four InfiniBand NDR HCAs. The memory capacities are 120~GB of LPDDR5X memory per CPU (480~GB per node) and 96~GB of HBM3 per GPU (384~GB per node).
The theoretical peak performance of a single GPU is 66.9~TFLOP/s in single precision.

The Fugaku supercomputer consists of 158,976 compute nodes, each equipped with a Fujitsu A64FX processor containing 48 computing cores
and 32 GiB of memory per node.
The theoretical peak performance per processor, running at 2.0 GHz, is 6.1\,TFLOP/s for single precision and 3.0\,TFLOP/s for double precision.

The Rusty cluster at the Flatiron Institute is equipped with the Genoa nodes, the rtxblackwell nodes, and the amdgpu nodes. We used them only to evaluate the gravitational kernel throughput. The Genoa nodes are equipped with two AMD EPYC™ 9474F processors, each with 48 compute cores, providing 96 cores per node and 1.5 TiB of memory. At a clock speed of 4.1 GHz, the theoretical peak performance per processor is 6.3\,TFLOP/s for single precision. The rtxblackwell nodes consist of 2 Intel Xeon 6960P processors (GNR) and 8 NVIDIA RTX PRO 6000 Blackwell GPUs per node. The memory capacities per node are 1 TiB of DRAM for the CPUs (500 GiB DRAM per CPU) and 783 GiB for the GPUs (97.8 GiB per GPU).
The theoretical peak performance of a single GPU is 120 TFLOP/s in single-precision.
Each amdgpu node consists of 8 AMD Instinct MI300X GPUs. The theoretical peak performance of a single GPU is 81.7\,TFLOP/s in single precision.

The theoretical peaks of these are summarized in Table~\ref{tab:theoretical_peaks}. 

{
\setlength{\tabcolsep}{3pt}
\begin{table*}[]
    \centering
     \caption{Summary of the theoretical peaks in single precision (vector) for a single CPU core or a single GPU.}
    \begin{tabular}{lll}
    \hline
    System  & Devices & Theoretical peak\\
    \hline
    Aurora (CPU) &  Intel Xeon Max 9470 (SPR)   &   224 GFLOP/s (3.5 GHz)   \\ 
    Aurora (GPU) &   Intel Data Center Max (PVC) &   21 TFLOP/s (a tile)    \\
    Frontier (CPU) & AMD EPYC 7A53 (Trent) &  113 GFLOP/s (3.5 GHz)\\
    Frontier (GPU) & AMD MI250X &  23.9$^\dagger$ $|$ 47.8$^\ddagger$ TFLOP/s (a GCD) \\
    JUPITER (CPU) & NVIDIA GH200 (Grace)  &  99.2 GFLOP/s (3.1 GHz) \\ 
    JUPITER (GPU) & NVIDIA GH200 (H100) &  66.9 TFLOP/s  \\
    Rusty (CPU) &   AMD EPYC 9474F (Genoa) & \qty{131}{GFLOP/s} (4.1 GHz) \\ 
    Rusty (CPU) &   Intel Xeon 6960P (GNR) & \qty{249.6}{GFLOP/s} (3.9 GHz) \\
    Rusty (GPU) & AMD Instinct MI300X & 81.7$^\sharp$ $|$ 163.4$^\flat$ TFLOP/s \\
    Rusty (GPU) & NVIDIA RTX PRO 6000 Blackwell & 120 TFLOP/s \\
    Fugaku (CPU) &  Fujitsu A64FX &  128 GFLOP/s (2.0 GHz) \\
    \hline
    \end{tabular}
    \label{tab:theoretical_peaks}
    
$\dagger$: non-packed vector FP32, $\ddagger$: packed FP32, $\sharp$: single-issue non-packed vector FP32 \\
$\flat$: single-issue packed FP32 or dual-issue non-packed vector FP32

\vspace{-0.3cm}
\end{table*}

}

\subsection{Measurement Methodology \label{sec:measurement_methods}}

We evaluate not only the performance of the entire application, but also the performance of a single GPU (tile/GCD) or a single CPU core on the aforementioned systems to measure efficiency across multiple environments.
The performance of the interaction kernels is measured by counting the number of interactions, multiplying by the number of operations per interaction, and dividing by the measured wall-clock time. The reported performance represents the mean over ten runs. The wall-clock time was measured using {\tt MPI\_Wtime}. The number of operations is summarized in Table~\ref{tab:kernels-transposed}.

Our primary target is to achieve high throughput in time-to-solution (number of particles processed per second) rather than FLOP/s in the application. To this end, we optimize the tree-code parameters, such as the number of particles that share an interaction list (n\_group) and the maximum number of particles in the leaf cell (n\_leaf) to minimize the time-to-solution. Optimal values for these parameters vary by system. Generally speaking, as the value of n\_group increases, the interaction lists become longer and, as a result, the value of FLOP/s looks better. However, the time-to-solution increases when we adopt too large n\_group.

For the scaling measurement, we used wall-clock time ({\tt MPI\_Wtime}). The first seven steps are spent on load balancing by adjusting the domain coordinates. After that, we averaged the wall-clock time of the slowest MPI process from the 8th to 10th steps. We assign one MPI process per GPU tile on Aurora (12 MPI processes per node), one per GCD on Frontier (8 MPI processes per node), and one per GPU on JUPITER (4 MPI processes per node).

\subsection{Model}
\label{sec:model}
The initial conditions are generated on the fly at the beginning of the simulation using Action-based Galaxy Modelling Architecture (AGAMA) \cite{Vasiliev2019}\footnote{https://github.com/GalacticDynamics-Oxford/Agama} modified for parallel generation for each given domain and self-consistent initialization of the gas disk component\footnote{https://github.com/tetsuroasano/Agama}.

The DM is distributed according to a broken power law, forming a DM halo. Inside it, stars and gas form a rotating disk (see Fig.~\ref{fig:disk_galaxy}). The disk density decreases exponentially from the center to the outer regions. A small amount of stars and gas is also distributed in the halo. While the particles are homogeneously distributed at the beginning of cosmological large-scale structure formation simulations, MW-like models are initially highly concentrated toward the center. 
Therefore, the domain volume assigned to each MPI process varies drastically. Fig. \ref{fig:domain} presents an example of the domain coordinates and the distribution of the domain volumes. This extreme variation makes load balancing among the MPI processes of our model much more challenging than in large-scale cosmological simulations.

Our model parameters follow those of a previous study \cite{McMillan2017}. The total mass of each component is $1.1\times 10^{12} M_{\odot}$ for DM, $5.4\times10^{10} M_{\odot}$ for stars, and $1.2\times 10^{10} M_{\odot}$ for gas. We adopted the same mass resolution for gas, DM, and initially set star particles. A realistic stellar mass spectrum is assigned to newly born stars. {\bf The mass resolution of our largest run is $\sim10,000$ for DM and $\sim1,000$ for gas better than the current-state-of-the-art\cite{Richingsetal2022} (see Fig.~\ref{fig:Res}).}

\section{Performance Results}

\subsection{Performance of interaction kernels}

Table~\ref{tab:kernels-transposed} summarizes the performance of interaction kernel calculations measured on a single CPU core, GPU device, GPU tile, or Graphics Compute Die, where applicable. This measurement includes tree traversal to generate the interaction lists, but not tree construction. 
In the kernel benchmarks, we used an initial condition of particles uniformly arranged within a cubic domain at unit number density. For each benchmark configuration, an interaction list was constructed and supplied to the corresponding kernel. We repeated each kernel calculation ten times for each configuration and used the mean elapsed time to compute sustained throughput.
For these benchmarks of non-blocking gravity kernels on a single GPU, tile, or GCD, we used the same number of CPU cores as in the MW Galaxy simulation.

For the gravitational force kernel calculations, we developed both CUDA and SYCL versions. Both versions employ the non-blocking implementation (see Section \ref{sec:GPU_acceleration}) and exceed an efficiency of 60\% on NVIDIA H100 GPUs, which is 1.5 times faster than the blocking implementation (see Section~\ref{sec:GPU_acceleration}). We also evaluated the SYCL version on Intel and AMD GPUs. On Aurora Intel GPUs, the efficiency achieved 66\%. 
For AMD GPUs (MI250X and MI300X), the appropriate theoretical peak is not straightforward to define due to packed FP32 instructions and dual-issue execution. Our implementation explicitly uses both non-packed vector FP32 and packed FP32 where applicable, whereas dual-issue is not directly controllable.
We therefore calculated the efficiency relative to the theoretical peaks of both unpacked vector FP32 and packed FP32 with single-issue execution; the true efficiency would lie between them ($\sim 40$\% and $\sim80$--90\%). The CUDA version also achieved an efficiency of 54\% on Blackwell, demonstrating performance portability to emerging GPU architectures expected in future supercomputers.  
In addition to the GPU implementations, the PIKG-generated CPU gravity kernel also achieves high single-core performance on Intel SPR and GNR CPUs and AMD Genoa CPUs.

For the hydrodynamical force, density, and pressure calculations, the interaction kernels are vectorized using SIMD instructions generated with PIKG. PIKG supports multiple SIMD instruction sets, including AVX-512 and AVX2 for x86 CPUs and SVE for ARM CPUs such as A64FX. 
Especially, the PIKG-generated AVX-512 kernels achieve high single-core throughput on Intel SPR, Intel GNR, and AMD Genoa.
Although PIKG can also generate GPU kernels for the hydrodynamical force calculation, they are not yet sufficiently optimized; therefore, we use the CPU implementation in this work.

\begin{table*}[htbp]
\centering
\caption{Asymptotic single-core or single-device performance of interaction kernels with percentages relative to theoretical peak performance.}
\label{tab:kernels-transposed}
\begin{tabular}{c|ccc}
\hline
kernel & Gravity & Hydro density/pressure & Hydro force \\
\hline
\diagbox{system}{\# of operations} & 27 & 73 & 101 \\
\hline
Rusty/MI300X (SYCL, non-blocking$^{\ddag}$) & \qty{63.3}{TFLOP/s} (\num{77.5}\%$^{\sharp}$ $|$ \num{38.8}\%$^{\flat}$) & - & - \\
Rusty/Blackwell (CUDA, non-blocking$^{\ddag}$) & \qty{64.9}{TFLOP/s} (\num{54.0}\%) & - & - \\
Aurora/PVC tile (SYCL, non-blocking) & \qty{14.0}{TFLOP/s} (\num{66.7}\%) & - & - \\
Frontier/MI250X GCD (SYCL, non-blocking)& \qty{21.4}{TFLOP/s} (\num{89.5}\%$^{\sharp}$ $|$ \num{44.8}\%$^{\flat}$) & - & - \\
JUPITER/H100 (CUDA, blocking) & \qty{28.0}{TFLOP/s} (\num{41.9}\%)$^{\dagger}$  & - & - \\
JUPITER/H100 (CUDA, non-blocking) & \qty{41.2}{TFLOP/s} (\num{61.6}\%) & - & - \\
JUPITER/H100 (SYCL, non-blocking) & \qty{42.9}{TFLOP/s} (\num{64.1}\%) & - & - \\
\hline
Aurora/SPR & \qty{114.8}{GFLOP/s} (\num{51.3}\%)$^{\dagger}$ & \qty{92.7}{GFLOP/s} ({\num{41.4}}\%)$^{\dagger}$ & \qty{100.289}{GFLOP/s} ({\num{44.8}}\%)$^{\dagger}$ \\
Frontier/Trent & \qty{67.9}{GFLOP/s} ({\num{60.0}}\%)$^{\dagger}$ & \qty{11.4}{GFLOP/s} ({\num{10.0}}\%)$^{\dagger}$  & \qty{22.9}{GFLOP/s} ({\num{20.2}}\%)$^{\dagger}$ \\
JUPITER/Grace & \qty{33.0}{GFLOP/s} ({\num{33.3}}\%)$^{\dagger}$ & \qty{20.6}{GFLOP/s} ({\num{20.8}}\%)$^{\dagger}$  & \qty{22.2}{GFLOP/s} ({\num{22.4}}\%)$^{\dagger}$ \\

\hline
Fugaku/A64FX & \qty{37.7}{GFLOP/s} (\num{29.4}\%)$^{\dagger}$ & \qty{21.9}{GFLOP/s} (\num{17.1}\%)$^{\dagger}$ & \qty{19.8}{GFLOP/s} (\num{15.4}\%)$^{\dagger}$ \\
Rusty/Genoa & \qty{90.6}{GFLOP/s} (\num{69.1}\%)$^{\dagger}$ & \qty{87.6}{GFLOP/s} (\num{66.8}\%)$^{\dagger}$ & \qty{81.5}{GFLOP/s} (\num{62.1}\%)$^{\dagger}$ \\ 
Rusty/GNR & \qty{139.5}{GFLOP/s} (\num{55.9}\%)$^{\dagger}$ & \qty{108.5}{GFLOP/s} (\num{43.5}\%)$^{\dagger}$ & \qty{116.5}{GFLOP/s} (\num{46.7}\%)$^{\dagger}$ \\ 
\hline
\end{tabular}

$\dagger$: using kernels auto-generated with PIKG. $\ddag$: `non-blocking' indicates the host-device data transfer using Stream. \\
$\sharp$: single-issue non-packed vector FP32.
$\flat$: single-issue packed FP32
\vspace{-0.8cm}
\end{table*}

\subsection{Weak and strong scaling}

\begin{figure}
\includegraphics[width=7.5cm]{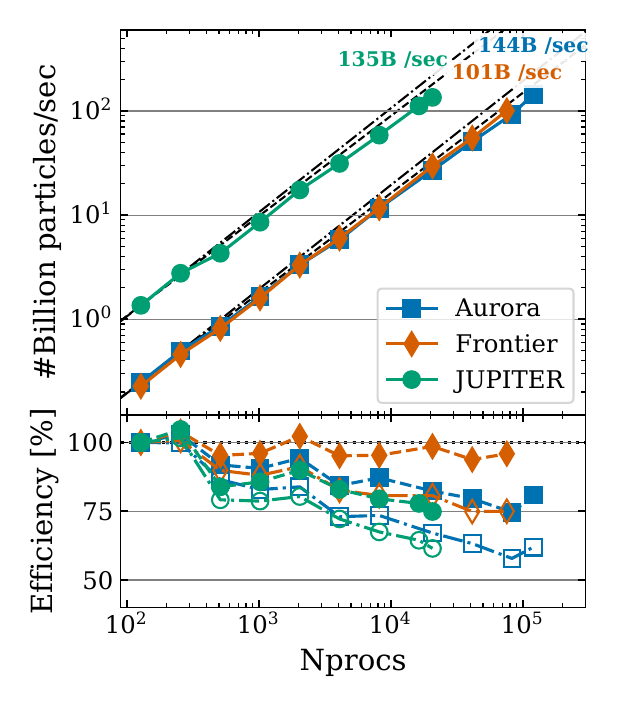}
\vspace{-0.5cm}
\caption{Weak-scaling relation (number of particles processed per second) as a function of the number of MPI processes for Aurora (blue), Frontier (orange), and JUPITER (green). Each MPI process initially contains {39.8M, 70.6M, and 106M particles for Aurora, Frontier, and JUPITER,} respectively. The dashed-dotted and dashed lines indicate ideal relations but $\propto N$ and $\propto N / \log N$, respectively, because for a tree code, the calculation cost increases following $\log N$, as the number of particles, $N$, increases. The lower panel shows efficiency relative to both ideal relations.}
\label{fig:weak_scale}
\vspace{-0.5cm}
\end{figure}

\begin{figure}
\includegraphics[width=7.5cm]{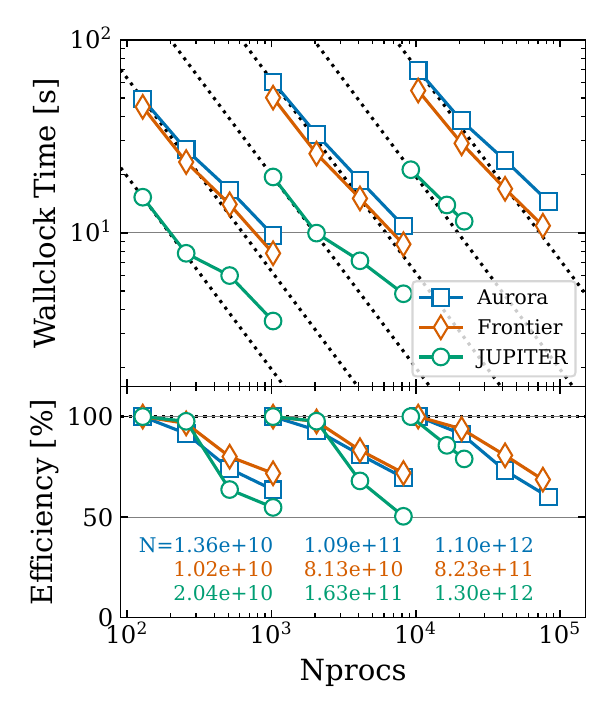}
\vspace{-0.5cm}
\caption{Strong-scaling relation (wallclock time per timestep) as a function of MPI processes for Aurora, Frontier, and JUPITER, with the lower panel showing efficiency relative to the ideal case. The dashed lines in the top panel indicate $\propto N_{\rm procs}^{-1}$.}
\label{fig:strong_scale}
\vspace{-0.5cm}
\end{figure}

Fig.~\ref{fig:weak_scale} shows the result of weak scaling measured using up to Aurora 10,040 nodes (120,472 GPU tiles), Frontier 9,477 nodes (75,816 GCDs), and JUPITER 5,184 nodes (20,736 GPUs), corresponding to 94.5\%, 96.2\%, and 88.1\% of each system, respectively.
The total number of particles for the largest run is $4.8\times10^{12}$, 5.4 $\times 10^{12}$, and $2.3\times10^{12}$ for Aurora, Frontier, and JUPITER, respectively. Fig.~\ref{fig:strong_scale} shows the result of strong scaling. The wall-clock time per step can drop to 4 seconds even with $\sim 8,000$ MPI processes on JUPITER for $10^{11}$ particles. We will discuss the time-to-solution in Section \ref{sec:time-to-solution}. 

\begin{figure*}
\centering
\includegraphics[width=18.0cm]{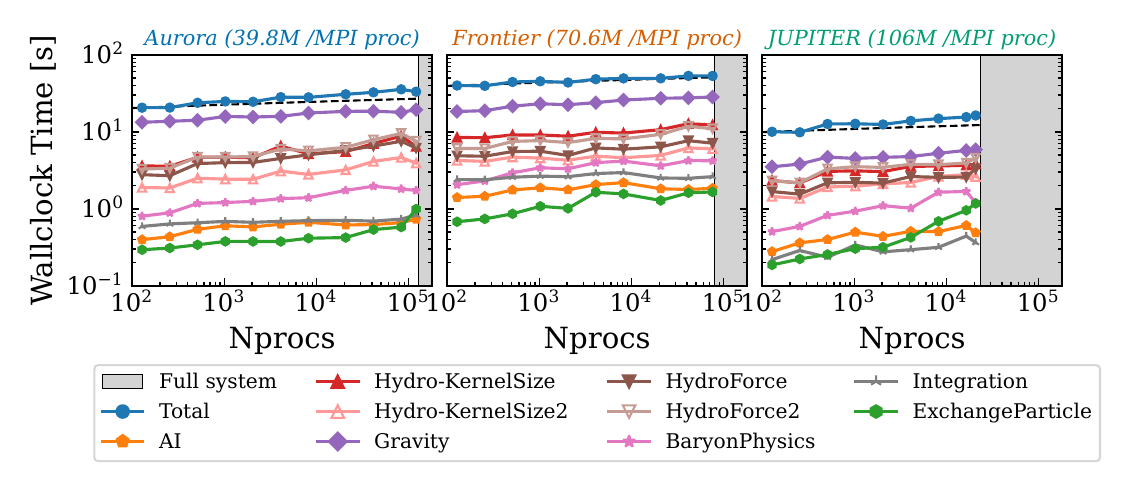}
\vspace{-0.3cm}
\caption{Breakdown and weak scaling. The colors are the same as the colors in Fig.~\ref{fig:overview}. Since the hydrodynamical force and kernel size calculations are necessary twice per step, we show them twice in this plot. The dashed line indicates $\propto \log N$. The vertical line in each panel represents the total system size. For each, the time of the slowest process is shown.
Each MPI process initially contains 39.8M, 70.6M, and 106M particles for Aurora, Frontier, and JUPITER, respectively.}
\label{fig:break_down}
\vspace{-0.5cm}
\end{figure*}

The breakdown of the wall-clock time is shown in Fig.~\ref{fig:break_down}. Although the gravitational force calculation, including tree construction, LET exchange, and tree traversal, is the most computationally and communication-intensive component, it scales well. The hydrodynamic calculations do not scale as well as the gravity calculation, but their wall-clock time remains sufficiently short even with more than 100,000 MPI processes.
The bottlenecks in these hydrodynamics calculations stem from load imbalance and MPI communication wait times. As shown in Fig.~\ref{fig:domain}, the distribution of gas particles is highly inhomogeneous. It is impossible to determine a domain that balances both gravity and hydrodynamics calculations. 
In addition, hydrodynamic calculations require data on neighbor particles within the kernel size, and these particles are often in the neighboring domain. To gather the neighbor-particle data, the hydro calculation requires MPI communication twice per calculation step (see Fig.~\ref{fig:overview}). This is ultimately faster than single LET exchange and gathering all the particles at the boundary (see Fig.~\ref{fig:neighbors}).

Counting all the operations in the entire application is impractical, so we evaluate the throughput of the gravitational force calculation, which is the primary bottleneck. This includes tree traversal and interaction-list generation on CPUs, interaction calculation on GPUs, and host-device data transfers. We evaluated its throughput during execution of the entire application. Since the gravitational force calculation was performed independently on each MPI process without synchronization, we summed the throughput obtained from each process. The throughput on each MPI process was evaluated as described in Section~\ref{sec:measurement_methods}.
Using this methodology, \textbf{we achieved 976 PFLOP/s on 10,040 Aurora nodes, 847 PFLOP/s on 9,477 Frontier nodes, and 778 PFLOP/s on 5,184 JUPITER nodes for the gravitational interaction calculation on vector FP32.}

\subsection{Time-to-solution} \label{sec:time-to-solution}
\textbf{We achieved a similarly high throughput across multiple systems: 144B particles processed per second using 10,040 Aurora nodes, 101B particles processed per second using 9,477 Frontier nodes, and 135B particles processed per second using 5,184 JUPITER nodes.}
The Aurora's figure is approximately three times that of one of the Gordon-Bell Prize finalists in 2025 (46.6B particles processed per second)\cite{2025hpcn.conf...25F}, although their target model is a more homogeneous distribution of particles.

Compared with our previous simulations of an MW model with $3\times10^{11}$ particles last year, benchmarked on the entire system of the supercomputer Fugaku (148,900 nodes) \cite{Hirashima_SC25}, we achieved simulations with more than 10 times as many particles.
At the same time, we achieved a nearly ten-fold increase in throughput, from $1.5\times 10^{10}$ particles per second on Fugaku to nearly ten times that value in our new simulations. 
If we consider a practical situation, using $10^{11}$ particles ($10$ solar masses per particle for the dark matter and star-by-star for the stars), our code can integrate one step only in $4$ seconds using $\sim2,000$ JUPITER nodes ($\sim$8000 MPI processes) according to the strong-scaling result.
Since the timestep is 2,500 years and the necessary integration time for one simulation is $10^9$ years, $4$ seconds $\times$ $10^9/2,500 = 1.6\times 10^{6}$ seconds is required. It means that \textbf{a simulation with 100 times the resolution of the current state-of-the-art finishes only in 19 days.}

\subsection{Comparison of exascale supercomputers with GPUs}

As described above, we achieved high throughput (number of particles processed per second) on Aurora, Frontier, and JUPITER equipped with Intel, AMD, and NVIDIA GPUs, respectively. We further discuss the differences among these three exascale supercomputers with GPUs.
Their system configurations differ not only in GPU architecture but also in other components, including CPUs. These differences also affect the time-to-solution in practical applications. Achieving consistently high throughput across such heterogeneous systems is therefore challenging.

The theoretical peak performance CPU-to-GPU ratios are 6.4\%, 1.9\%, and 10\% for Aurora, Frontier, and JUPITER, respectively.
Because the hydrodynamical interactions are calculated on CPUs, throughput depends on CPU performance.
The number of concurrent streams (queues) is also limited by the available CPU cores; on Aurora and Frontier, we could use only eight\footnote{The number of CPU cores per Aurora node is 104, and we used 12 MPI processes per node. Therefore, the maximum number of queues per process is 8.} and seven\footnote{The number of CPU cores per Frontier node is 64, and we used 8 MPI processes per node. However, one CPU core per MPI process is reserved for MPI communication, and as a result, the maximum number of queues is limited to 7. } queues, respectively (see Section~\ref{sec:GPU_acceleration}).
Host memory capacity further limits the number of particles per node.
The total host memory capacity of Frontier is approximately twice that of JUPITER. Therefore, the number of particles in the largest run on Frontier is also around twice that of JUPITER. 
However, the total number of particles used in the largest run on Frontier is larger than on Aurora, although Aurora's total host memory is greater than Frontier's. We attribute this to the larger number of MPI processes used on Aurora than on Frontier. Generally, more memory resources are required as the number of MPI processes increases, owing to, e.g., temporary and communication buffers.

\section{Implications }

\begin{figure}[htbp]
  \centering
  \includegraphics[width=1.\linewidth]{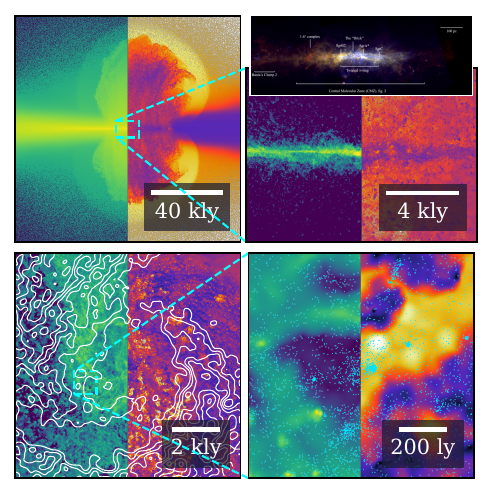}
  \caption{Snapshots of one of the PHEASANT runs with $3.4\times10^{9}$ particles. For each panel, the left and right color maps show the gas density and temperature, respectively. Top left: edge-on view of the disk. Outflow due to SNe is shown. Top right: (top) The MW central region observed with the Herschel telescope\cite{2025ApJ...984..156B}. (bottom) Edge-on view of our simulation. Bottom left: face-on view of the disk. The contour shows the spiral arms formed by old stars. Bottom right: zoom in on an arm. Dots indicate individual stars.}
  \label{fig:snapshot}
  \vspace{-0.5cm}
\end{figure}

Our simulation with more than five trillion particles reached the star-by-star resolution for an MW galaxy model.
The largest run follows $5.4 \times 10^{12}$ particles with a mass resolution of $0.22\,M_\odot$, enabling a star-by-star representation of an entire Milky Way-sized galaxy, for which the average stellar mass is estimated to be $\sim 0.3\,M_\odot$.
The simulation also achieved the same mass resolution for DM particles as for stars and gas, incorporating physical models beyond hydrodynamics and gravitational forces, such as individual star formation, SN feedback from massive stars, and chemical evolution. These realistic, high-resolution simulations (see Fig.~\ref{fig:snapshot}) enable direct comparison with current and future multi-wavelength, multi-physics observational data from ALMA, Gaia, and JWST. By analyzing the time-sequential data of the simulation, we will be able to reveal the dynamical structure of the MW Galaxy and its relation to individual stars, including the Sun. 

We showed that our code can complete a model on a practical timescale, a few weeks for $10^{11}$--$10^{12}$ particles. 
Our new implementation provides a fast, GPU-accelerated gravity solver, which speeds up the most computationally expensive part of the simulation: the calculation of gravitational interactions. This efficient framework enables us to add more physics into the simulation.
For more realistic future galaxy simulations, we would need to include additional physics, such as models of molecules and dust formation, gas accretion to black holes, radiation, and magnetic fields, although the present simulations already include multi-physics. 

Portability is also an important requirement for community codes. Both the SYCL and CUDA implementations make the code highly portable. 
The automatic generation of optimized interaction kernels also supports portability. 
We demonstrated that kernels generated with PIKG achieve excellent performance across a wide variety of architectures, including both CPU and GPU (CUDA) implementations. A SYCL version will be developed in the near future.
By keeping the tree construction on CPUs, the code remains portable. For this model, the hydrodynamical interactions are calculated on CPUs because they are faster than GPUs. However, using auto-generated kernels with PIKG, we can easily switch from CPUs to GPUs depending on the target models. PIKG is applicable not only to gravity and hydrodynamics but also to other interactions, such as molecular dynamics.

The surrogate modeling approach can also be generalized beyond astrophysical problems to other research fields. 
AI surrogate modeling accelerates simulations and bridges wider physical scales, opening new pathways in various real-world applications, including climate modeling \cite{Katwyk+26}, space forecasting \cite{Camporeale+19}, and low-temperature plasma \cite{Trieschmann+23}.

 \section*{Acknowledgment}
\vspace{-0.1cm}

This research used computational resources of the Argonne Leadership Computing Facility (ALCF), the Oak Ridge Leadership Computing Facility (OLCF), the Scientific Computing Core at the Flatiron Institute, University of Tsukuba, National Astronomical Observatory of Japan, J\"{u}lich Supercomputing Centre (JSC) through JUPITER Research and Early Access Program (JUREAP), RIKEN Center for Computational Science (Project ID: hp230204, hp240219, hp250226, hp250186, hp260111), the Joint Center for Advanced High Performance Computing (JCAHPC) through ``Large-scale HPC Challenge'' Project, and the University of Tokyo through Recommendation Program for Young Researchers and Woman Researchers.
This study was partially supported by MEXT as ``Program for Promoting Researches on the Supercomputer Fugaku'' (Grant Number JPMXP1020230406), Research Organization for Information Science and Technology as the Advanced User-support Program (Full-node scale simulations on Fugkau), JSPS KAKENHI (21K03614, 21K03633, 22H01429, 22KJ1153, 22J11943, 23K03446, 23K20035, 24H00004, 24K07095, 25H00625, 25H00664, 25H00671, 25K01046, 26K07153, 26K00730, and 26K00744), JST FOREST (JPMJFR2367), and Initiative on Promotion of Supercomputing for Young or Women Researchers and Excellent Young Researcher Program of The University of Tokyo.
JUPITER is funded by the EuroHPC Joint Undertaking, the German Federal Ministry of Research, Technology and Space, and the Ministry of Culture and Science of the German state of North Rhine-Westphalia.
The authors thank NVIDIA, the ALCF, OLCF, JSC, and JCAHPC for their support, and Jeremy Karam, Brent Tan, Geraud Krawezik, Francisco Villaescusa-Navarro, and Junichi Baba for useful comments.
K.H. thanks RIKEN’s SPDR fellowship and CCA at the Flatiron Institute for hospitality.
T.A. acknowledges the support of the JSPS Overseas Research Fellowship and the Project PID2024-160244NB-I00 funded by MICIU/AEI /10.13039/501100011033 and by FEDER, UE, and the Institute of Cosmos Sciences University of Barcelona (ICCUB, Unidad de Excelencia `Mar\'{\i}a de Maeztu’) through grant CEX2019-000918-M.

\vspace{-0.2cm}

\bibliographystyle{IEEEtranDOI}
\bibliography{reference_min,reference_SC26}

@ARTICLE{2025ApJ...984..156B,
       author = {{Battersby}, Cara and others},
        title = "{3D CMZ. I. Central Molecular Zone Overview}",
      journal = {\apj},
         year = 2025,
        month = may,
       volume = {984},
       number = {2},
          eid = {156},
        pages = {156},
          doi = {10.3847/1538-4357/adb5f0},
archivePrefix = {arXiv},
       eprint = {2410.17334},
 primaryClass = {astro-ph.GA},
       adsurl = {https://ui.adsabs.harvard.edu/abs/2025ApJ...984..156B}
}

@ARTICLE{2023Natur.623..292K,
       author = {{Koelemay}, L.~A. and {Gold}, K.~R. and {Ziurys}, L.~M.},
        title = "{Phosphorus-bearing molecules PO and PN at the edge of the Galaxy}",
      journal = {\nat},
         year = 2023,
        month = nov,
       volume = {623},
       number = {7986},
        pages = {292-295},
          doi = {10.1038/s41586-023-06616-1},
       adsurl = {https://ui.adsabs.harvard.edu/abs/2023Natur.623..292K}
}

@ARTICLE{2022Natur.601..334Z,
       author = {{Zucker}, Catherine and others},
        title = "{Star formation near the Sun is driven by expansion of the Local Bubble}",
      journal = {\nat},
         year = 2022,
        month = jan,
       volume = {601},
       number = {7893},
        pages = {334-337},
          doi = {10.1038/s41586-021-04286-5},
archivePrefix = {arXiv},
       eprint = {2201.05124},
 primaryClass = {astro-ph.GA},
       adsurl = {https://ui.adsabs.harvard.edu/abs/2022Natur.601..334Z}
}

@INPROCEEDINGS{Warren_Salmon_92,
       author = {{Warren}, M.~S. and {Salmon}, J.~K.},
        title = "{Astrophysical N-body simulations using hierarchical tree data structures}",
    booktitle = {Proceedings Supercomputing '92},
         year = 1992,
        month = jan,
          eid = {18},
        pages = {18},
          doi = {10.1109/SUPERC.1992.236647},
       adsurl = {https://ui.adsabs.harvard.edu/abs/1992scom.conf...18W}
}

@ARTICLE{2018Natur.561..360A,
       author = {{Antoja}, T. and others},
        title = "{A dynamically young and perturbed Milky Way disk}",
      journal = {\nat},
         year = 2018,
        month = sep,
       volume = {561},
       number = {7723},
        pages = {360-362},
          doi = {10.1038/s41586-018-0510-7},
archivePrefix = {arXiv},
       eprint = {1804.10196},
 primaryClass = {astro-ph.GA},
       adsurl = {https://ui.adsabs.harvard.edu/abs/2018Natur.561..360A}
}

@ARTICLE{2025MNRAS.539....1D,
       author = {{David-Cl{\'e}ris}, T. and {Laibe}, G. and {Lapeyre}, Y.},
        title = "{The SHAMROCK code: I - smoothed particle hydrodynamics on GPUs}",
      journal = {\mnras},
         year = 2025,
        month = may,
       volume = {539},
       number = {1},
        pages = {1-33},
          doi = {10.1093/mnras/staf444},
archivePrefix = {arXiv},
       eprint = {2503.09713},
 primaryClass = {astro-ph.IM},
       adsurl = {https://ui.adsabs.harvard.edu/abs/2025MNRAS.539....1D}
}

@INPROCEEDINGS{2025hpcn.conf...25F,
       author = {{Frontiere}, Nicholas and others},
        title = "{Cosmological Hydrodynamics at Exascale: A Trillion-Particle Leap in Capability}",
    booktitle = {SC '25: Proceedings of the International Conference for High Performance Computing},
         year = 2025,
        month = nov,
        pages = {25-35},
          doi = {10.1145/3712285.3771786},
archivePrefix = {arXiv},
       eprint = {2510.03557},
 primaryClass = {cs.DC},
       adsurl = {https://ui.adsabs.harvard.edu/abs/2025hpcn.conf...25F}
}

@inproceedings{Hirashima_SC25,
author = {Hirashima, Keiya and others},
title = {The First Star-by-star $N$-body/Hydrodynamics Simulation of Our Galaxy Coupling with a Surrogate Model},
year = {2025},
isbn = {9798400714665},
publisher = {Association for Computing Machinery},
address = {New York, NY, USA},
url = {https://doi.org/10.1145/3712285.3759866},
doi = {10.1145/3712285.3759866},
booktitle = {Proceedings of the International Conference for High Performance Computing, Networking, Storage and Analysis},
pages = {1859–1873},
numpages = {15},
location = {
},
series = {SC '25}
}

@inproceedings{Hamada2009GB,
author = {Hamada, Tsuyoshi and Narumi, Tetsu and Yokota, Rio and Yasuoka, Kenji and Nitadori, Keigo and Taiji, Makoto},
title = {42 TFlops hierarchical N-body simulations on GPUs with applications in both astrophysics and turbulence},
year = {2009},
isbn = {9781605587448},
publisher = {Association for Computing Machinery},
address = {New York, NY, USA},
url = {https://doi.org/10.1145/1654059.1654123},
doi = {10.1145/1654059.1654123},
booktitle = {Proceedings of the Conference on High Performance Computing Networking, Storage and Analysis},
articleno = {62},
numpages = {12},
location = {Portland, Oregon},
series = {SC '09}
}

@ARTICLE{Katwyk+26,
       author = {{Van Katwyk}, Peter and {Fox-Kemper}, Baylor and {Hewitt}, Helene T. and {Bergen}, Karianne J.},
        title = "{Rewiring climate modeling with machine learning emulators}",
      journal = {Communications Earth and Environment},
         year = 2026,
        month = jan,
       volume = {7},
       number = {1},
          eid = {107},
        pages = {107},
          doi = {10.1038/s43247-026-03238-z},
       adsurl = {https://ui.adsabs.harvard.edu/abs/2026ComEE...7..107V}
}

@ARTICLE{Trieschmann+23,
       author = {{Trieschmann}, Jan and {Vialetto}, Luca and {Gergs}, Tobias},
        title = "{Review: Machine learning for advancing low-temperature plasma modeling and simulation}",
      journal = {Journal of Micro/Nanopatterning, Materials, and Metrology},
         year = 2023,
        month = oct,
       volume = {22},
          eid = {041504},
        pages = {041504},
          doi = {10.1117/1.JMM.22.4.041504},
archivePrefix = {arXiv},
       eprint = {2307.00131},
 primaryClass = {physics.plasm-ph},
       adsurl = {https://ui.adsabs.harvard.edu/abs/2023JMNMM..22d1504T}
}

@ARTICLE{Camporeale+19,
       author = {{Camporeale}, E.},
        title = "{The Challenge of Machine Learning in Space Weather: Nowcasting and Forecasting}",
      journal = {Space Weather},
         year = 2019,
        month = aug,
       volume = {17},
       number = {8},
        pages = {1166-1207},
          doi = {10.1029/2018SW002061},
archivePrefix = {arXiv},
       eprint = {1903.05192},
 primaryClass = {physics.space-ph},
       adsurl = {https://ui.adsabs.harvard.edu/abs/2019SpWea..17.1166C}
}

@ARTICLE{Hirashima2025ApJ,
       author = {{Hirashima}, Keiya and others},
        title = "{ASURA-FDPS-ML: Star-by-star Galaxy Simulations Accelerated by Surrogate Modeling for Supernova Feedback}",
      journal = {\apj},
         year = 2025,
        month = jul,
       volume = {987},
       number = {1},
          eid = {86},
        pages = {86},
          doi = {10.3847/1538-4357/add689},
archivePrefix = {arXiv},
       eprint = {2410.23346},
 primaryClass = {astro-ph.GA},
       adsurl = {https://ui.adsabs.harvard.edu/abs/2025ApJ...987...86H}
}

@ARTICLE{BarnesHut1986,
       author = {{Barnes}, Josh and {Hut}, Piet},
        title = "{A hierarchical O(N log N) force-calculation algorithm}",
      journal = {\nat},
         year = 1986,
        month = dec,
       volume = {324},
       number = {6096},
        pages = {446-449},
          doi = {10.1038/324446a0},
       adsurl = {https://ui.adsabs.harvard.edu/abs/1986Natur.324..446B}
}

@ARTICLE{HernquistKatz1989,
       author = {{Hernquist}, Lars and {Katz}, Neal},
        title = "{TREESPH: A Unification of SPH with the Hierarchical Tree Method}",
      journal = {\apjs},
         year = "1989",
        month = "Jun",
       volume = {70},
        pages = {419},
          doi = {10.1086/191344},
       adsurl = {https://ui.adsabs.harvard.edu/abs/1989ApJS...70..419H}
}

@ARTICLE{Iwasawaetal2016,
   author = {{Iwasawa}, M. and {Tanikawa}, A. and {Hosono}, N. and {Nitadori}, K. and 
	{Muranushi}, T. and {Makino}, J.},
    title = "{Implementation and performance of FDPS: a framework for developing parallel particle simulation codes}",
  journal = {\pasj},
archivePrefix = "arXiv",
   eprint = {1601.03138},
 primaryClass = "astro-ph.IM",
     year = 2016,
    month = aug,
   volume = 68,
      eid = {54},
    pages = {54},
      doi = {10.1093/pasj/psw053},
   adsurl = {http://ads.nao.ac.jp/abs/2016PASJ...68...54I}
}

@INPROCEEDINGS{Bedorfetal2014,
author={J. B{\'e}dorf and others},
booktitle={SC14: International Conference for High Performance Computing, Networking, Storage and Analysis},
title={24.77 Pflops on a Gravitational Tree-Code to Simulate the Milky Way Galaxy with 18600 GPUs},
year={2014},
pages={54-65},
doi={10.1109/SC.2014.10},
ISSN={2167-4329},
month={Nov},}

@ARTICLE{SaitohMakino2013,
       author = {{Saitoh}, Takayuki R. and {Makino}, Junichiro},
        title = "{A Density-independent Formulation of Smoothed Particle Hydrodynamics}",
      journal = {\apj},
         year = "2013",
        month = "May",
       volume = {768},
       number = {1},
          eid = {44},
        pages = {44},
          doi = {10.1088/0004-637X/768/1/44},
archivePrefix = {arXiv},
       eprint = {1202.4277},
 primaryClass = {astro-ph.CO},
       adsurl = {https://ui.adsabs.harvard.edu/abs/2013ApJ...768...44S}
}

@ARTICLE{Springel+21,
       author = {{Springel}, Volker and {Pakmor}, R{\"u}diger and {Zier}, Oliver and {Reinecke}, Martin},
        title = "{Simulating cosmic structure formation with the GADGET-4 code}",
      journal = {\mnras},
         year = 2021,
        month = sep,
       volume = {506},
       number = {2},
        pages = {2871-2949},
          doi = {10.1093/mnras/stab1855},
archivePrefix = {arXiv},
       eprint = {2010.03567},
 primaryClass = {astro-ph.IM},
       adsurl = {https://ui.adsabs.harvard.edu/abs/2021MNRAS.506.2871S}
}

@ARTICLE{Richingsetal2022,
       author = {{Richings}, Alexander J. and {Faucher-Gigu{\`e}re}, Claude-Andr{\'e} and {Gurvich}, Alexander B. and {Schaye}, Joop and {Hayward}, Christopher C.},
        title = "{The effects of local stellar radiation and dust depletion on non-equilibrium interstellar chemistry}",
      journal = {\mnras},
         year = 2022,
        month = dec,
       volume = {517},
       number = {2},
        pages = {1557-1583},
          doi = {10.1093/mnras/stac2338},
archivePrefix = {arXiv},
       eprint = {2208.02288},
 primaryClass = {astro-ph.GA},
       adsurl = {https://ui.adsabs.harvard.edu/abs/2022MNRAS.517.1557R}
}

@ARTICLE{Ronneberger+15,
       author = {{Ronneberger}, Olaf and {Fischer}, Philipp and {Brox}, Thomas},
        title = "{U-Net: Convolutional Networks for Biomedical Image Segmentation}",
      journal = {arXiv e-prints},
         year = 2015,
        month = may,
          eid = {arXiv:1505.04597},
        pages = {arXiv:1505.04597},
          doi = {10.48550/arXiv.1505.04597},
archivePrefix = {arXiv},
       eprint = {1505.04597},
 primaryClass = {cs.CV},
       adsurl = {https://ui.adsabs.harvard.edu/abs/2015arXiv150504597R}
}

@ARTICLE{Hirashima+23b,
       author = {{Hirashima}, Keiya and others},
        title = "{Surrogate Modeling for Computationally Expensive Simulations of Supernovae in High-Resolution Galaxy Simulations}",
      journal = {arXiv e-prints},
         year = 2023,
        month = nov,
          eid = {arXiv:2311.08460},
        pages = {arXiv:2311.08460},
          doi = {10.48550/arXiv.2311.08460},
archivePrefix = {arXiv},
       eprint = {2311.08460},
 primaryClass = {astro-ph.GA},
       adsurl = {https://ui.adsabs.harvard.edu/abs/2023arXiv231108460H}
}

@misc{onnxruntime,
  title={ONNX Runtime},
  author={ONNX Runtime developers},
  year={2021},
  howpublished={\url{https://onnxruntime.ai/}},
  note={Version: x.y.z}
}

@misc{tensorflow,
title={ {TensorFlow}: Large-Scale Machine Learning on Heterogeneous Systems},
url={https://www.tensorflow.org/},
note={Software available from tensorflow.org},
author={
    Mart\'{i}n~Abadi and
    others},
  year={2015},
}

@ARTICLE{McMillan2017,
       author = {{McMillan}, Paul J.},
        title = "{The mass distribution and gravitational potential of the Milky Way}",
      journal = {\mnras},
         year = 2017,
        month = feb,
       volume = {465},
       number = {1},
        pages = {76-94},
          doi = {10.1093/mnras/stw2759},
archivePrefix = {arXiv},
       eprint = {1608.00971},
 primaryClass = {astro-ph.GA},
       adsurl = {https://ui.adsabs.harvard.edu/abs/2017MNRAS.465...76M}
}

@ARTICLE{Vasiliev2019,
       author = {{Vasiliev}, Eugene},
        title = "{AGAMA: action-based galaxy modelling architecture}",
      journal = {\mnras},
         year = 2019,
        month = jan,
       volume = {482},
       number = {2},
        pages = {1525-1544},
          doi = {10.1093/mnras/sty2672},
archivePrefix = {arXiv},
       eprint = {1802.08239},
 primaryClass = {astro-ph.GA},
       adsurl = {https://ui.adsabs.harvard.edu/abs/2019MNRAS.482.1525V}
}

@ARTICLE{Hu+2017,
       author = {{Hu}, Chia-Yu and {Naab}, Thorsten and {Glover}, Simon C.~O. and {Walch}, Stefanie and {Clark}, Paul C.},
        title = "{Variable interstellar radiation fields in simulated dwarf galaxies: supernovae versus photoelectric heating}",
      journal = {\mnras},
         year = 2017,
        month = oct,
       volume = {471},
       number = {2},
        pages = {2151-2173},
          doi = {10.1093/mnras/stx1773},
archivePrefix = {arXiv},
       eprint = {1701.08779},
 primaryClass = {astro-ph.GA},
       adsurl = {https://ui.adsabs.harvard.edu/abs/2017MNRAS.471.2151H}
}

@ARTICLE{Smith+18,
       author = {{Smith}, Matthew C. and {Sijacki}, Debora and {Shen}, Sijing},
        title = "{Supernova feedback in numerical simulations of galaxy formation: separating physics from numerics}",
      journal = {\mnras},
         year = 2018,
        month = jul,
       volume = {478},
       number = {1},
        pages = {302-331},
          doi = {10.1093/mnras/sty994},
archivePrefix = {arXiv},
       eprint = {1709.03515},
 primaryClass = {astro-ph.GA},
       adsurl = {https://ui.adsabs.harvard.edu/abs/2018MNRAS.478..302S}
}

@ARTICLE{Smith+21,
       author = {{Smith}, Matthew C. and others},
        title = "{Efficient early stellar feedback can suppress galactic outflows by reducing supernova clustering}",
      journal = {\mnras},
         year = 2021,
        month = sep,
       volume = {506},
       number = {3},
        pages = {3882-3915},
          doi = {10.1093/mnras/stab1896},
archivePrefix = {arXiv},
       eprint = {2009.11309},
 primaryClass = {astro-ph.GA},
       adsurl = {https://ui.adsabs.harvard.edu/abs/2021MNRAS.506.3882S}
}

@ARTICLE{Steinwandel+24a,
       author = {{Steinwandel}, Ulrich P. and others},
        title = "{The Structure and Composition of Multiphase Galactic Winds in a Large Magellanic Cloud Mass Simulated Galaxy}",
      journal = {\apj},
         year = 2024,
        month = jan,
       volume = {960},
       number = {2},
          eid = {100},
        pages = {100},
          doi = {10.3847/1538-4357/ad09e1},
archivePrefix = {arXiv},
       eprint = {2212.03898},
 primaryClass = {astro-ph.GA},
       adsurl = {https://ui.adsabs.harvard.edu/abs/2024ApJ...960..100S}
}

@ARTICLE{Hu+23,
       author = {{Hu}, Chia-Yu and others},
        title = "{Code Comparison in Galaxy-scale Simulations with Resolved Supernova Feedback: Lagrangian versus Eulerian Methods}",
      journal = {\apj},
         year = 2023,
        month = jun,
       volume = {950},
       number = {2},
          eid = {132},
        pages = {132},
          doi = {10.3847/1538-4357/accf9e},
archivePrefix = {arXiv},
       eprint = {2208.10528},
 primaryClass = {astro-ph.GA},
       adsurl = {https://ui.adsabs.harvard.edu/abs/2023ApJ...950..132H}
}

@ARTICLE{Hopkins+2018,
       author = {{Hopkins}, Philip F. and others},
        title = "{FIRE-2 simulations: physics versus numerics in galaxy formation}",
      journal = {\mnras},
         year = 2018,
        month = oct,
       volume = {480},
       number = {1},
        pages = {800-863},
          doi = {10.1093/mnras/sty1690},
archivePrefix = {arXiv},
       eprint = {1702.06148},
 primaryClass = {astro-ph.GA},
       adsurl = {https://ui.adsabs.harvard.edu/abs/2018MNRAS.480..800H}
}

@inproceedings{AdaptiveCPP,
author = {Alpay, Aksel and Heuveline, Vincent},
title = {SYCL beyond OpenCL: The architecture, current state and future direction of hipSYCL},
year = {2020},
isbn = {9781450375313},
publisher = {Association for Computing Machinery},
address = {New York, NY, USA},
url = {https://doi.org/10.1145/3388333.3388658},
doi = {10.1145/3388333.3388658},
booktitle = {Proceedings of the International Workshop on OpenCL},
articleno = {8},
numpages = {1},
location = {Munich, Germany},
series = {IWOCL '20}
}

\end{document}